\newif\ifreview
\reviewfalse

\ifreview
    \documentclass[sigconf,anonymous,review]{acmart}
\else
    \documentclass[sigconf,nonacm]{acmart}
\fi

\thanks{This is the authors' version of a paper accepted for publication in the 2027 volume of \textit{Proceedings on Privacy Enhancing Technologies} (PoPETs).}

\usepackage{popets}

\usepackage{enumitem}
\usepackage{multirow,multicol,makecell}
\usepackage{tikz}
\usepackage{pgfplots}
\pgfplotsset{compat=1.18}
\usetikzlibrary{calc}
\usepackage[ruled]{algorithm2e}
\usepackage{lipsum}
\let\epsilon\varepsilon
\usepackage{amsthm}
\newtheorem{theorem}{Theorem}
\newtheorem{lemma}[theorem]{Lemma}

\newtheorem{proposition}[theorem]{Proposition}
\theoremstyle{definition}
\newtheorem{definition}[theorem]{Definition}
\theoremstyle{remark}

\setcopyright{popets}
\copyrightyear{YYYY}

\acmYear{YYYY}
\acmVolume{YYYY}
\acmNumber{X}
\acmDOI{XXXXXXX.XXXXXXX}
\acmISBN{}
\acmConference{Proceedings on Privacy Enhancing Technologies}
\begin{document}

\title[Vertex Participation Privacy]{Vertex Participation Privacy: Edge-Decoupled Node Protection}

\author{Nicholas D'Silva}
\orcid{0009-0008-6195-7662}
\affiliation{%
  \institution{The University of New South Wales}
  \city{Sydney}
  \state{NSW}
  \country{Australia}}
\email{n.dsilva@unsw.edu.au}

\author{Surya Nepal}
\orcid{0000-0002-3289-6599}
\affiliation{%
  \institution{CSIRO \and The University of New South Wales}
  \city{Sydney}
  \state{NSW}
  \country{Australia}}
\email{surya.nepal@csiro.au}

\author{Salil S. Kanhere}
\orcid{0000-0002-1835-3475}
\affiliation{%
  \institution{The University of New South Wales}
  \city{Sydney}
  \state{NSW}
  \country{Australia}}
\email{salil.kanhere@unsw.edu.au}

\renewcommand{\shortauthors}{D'Silva et al.}

\begin{abstract}
Graph-structured data provide a powerful representation of entities and their relationships, but collecting, analysing, and releasing them raises significant privacy concerns. Differential Privacy (DP) is a framework for addressing these concerns and is typically instantiated on graphs as Edge-DP, which protects edges, or Node-DP, which protects vertices and all incident edges. While utility preservation is often manageable under Edge-DP, it remains challenging under Node-DP. At the same time, many graph analytics applications require protecting vertices while preserving as much structural information as possible. In this work, we introduce an incidence-based perspective on graph privacy and show that incidences form a fundamental structural unit from which existing graph DP notions can be recovered by managing incidence groups and cardinalities. Using this framework, we propose Vertex Participation Privacy (VPP), a privacy notion that protects vertices without necessarily treating all incident edges as private. We establish sensitivity bounds for several queries, design a VPP release mechanism, and evaluate it against state-of-the-art Node-DP methods. Results show substantial utility improvements while preserving intended privacy guarantees. Our findings establish incidences as a useful unifying primitive for graph DP, and position VPP as a practical alternative for vertex privacy-preserving graph analytics.
\end{abstract}

\keywords{graph privacy, differential privacy}

\maketitle

\section{Introduction}\label{introduction}
Graphs naturally represent entities and their relationships across diverse domains, including social networks, financial markets, telecommunications, and health care~\cite{ogb, snap, nr}. 
Their structure can reveal sensitive information through both relationships~\cite{Kifer11, Yuan24} and the presence or absence of entities in the graph~\cite{Narayanan08, Ji15}.
For example, membership in a sensitive communication network, participation in a confidential organisational network, or involvement in a minority or at-risk community may reveal private information even before considering individual relationships.

Differential Privacy (DP)~\cite{Dwork06} is a leading framework in data privacy, providing formal privacy guarantees by limiting the influence any individual component of a dataset can have on an analysis's output, typically through calibrated randomness that reduces data utility. Balancing privacy and utility is particularly challenging in graphs because their relational structure means that perturbing a small portion of the graph can affect a wide range of structural properties and the utility of downstream analyses.

Existing graph DP literature presents a largely binary choice between two dominating notions -- Edge-Differential Privacy~\cite{Karwa11} (Edge-DP) protects individual relationships, while Node-Differential Privacy~\cite{Kasiviswanathan13a} (Node-DP) protects a vertex along with its entire incident neighbourhood. This leaves open a natural question: ``Can we protect whether a vertex participates in a graph without requiring the protection of its entire incident neighbourhood?''

Edge-DP can be insufficient when privacy concerns centre on entities rather than relationships. Conversely, Node-DP may protect substantially more information than some applications require by coupling vertex privacy to all incident edges; while this may be appropriate in some settings, it can incur substantial utility loss when the application does not require it. For example, consider the structural analysis of a communication archive in which communication-event records (e.g., online messages) are retained and analysed as a graph where individuals are represented by vertices and communications are represented by edges. Such data arise in popular platforms like WhatsApp or Telegram. An individual's participation in this archive may itself be sensitive information. Edge-DP protects individual communication relationships but does not necessarily conceal participation, whereas Node-DP conceals participation together with all incident communication records, potentially perturbing a large amount of structural information used to analyse communication patterns, connectivity, and information flow within the network \cite{Josephs24, Whetsell21}. We therefore identify a distinct privacy objective of protecting vertices without %
treating all incident edges as private.

\vspace{-1mm}

\paragraph{Contributions}
To address this objective, we introduce Vertex Participation Privacy (VPP), a privacy notion that protects whether a vertex participates in a graph without treating its complete incident relationships as part of the protected contribution. Informally, VPP treats graphs as neighbouring when they differ in a single vertex along with the incidences induced by that vertex, while all other structures remain unchanged. Edge records are therefore handled under separately specified structural constraints rather than being implicitly treated as private through incidence. This contrasts with Node-DP, which additionally protects all incident edges.%

To this end, we introduce Incidence-DP, which takes an individual vertex–edge incidence as the primitive protected structural unit. By grouping incidences by structural location, e.g. on the same edge or at the same vertex, the framework can express different graph privacy semantics. We show that vertex-local incidence groups (i.e., groups of incidences all incident to the same vertex) yield VPP, and characterise their relationship to Edge-DP and Node-DP. Unlike bounded-degree projection~\cite{Kasiviswanathan13a, Raskhodnikova16} or restricted sensitivity methods~\cite{Blocki13}, which aim to improve utility while retaining an existing privacy notion, our approach changes the structural unit captured by the neighbouring relation. To summarise, our contributions are:
\begin{enumerate}[leftmargin=*]
    \item We propose \textit{Vertex Participation Privacy} (VPP), a privacy notion that protects whether a vertex participates in a graph without necessarily treating its complete incident relationships as part of the protected contribution, and characterise its relationship to existing graph privacy notions;
    \item We introduce \textit{Incidence-DP}, an incidence-based framework for graph privacy, and show how Edge-DP, Node-DP, and VPP arise as special cases by calibrating groups and cardinality;
    \item We derive sensitivity bounds for degree distribution, joint degree distribution, and assortativity under the proposed notions, with new bounds for relevant existing graph-DP settings;
    \item We develop an Incidence-DP-based graph-release framework and instantiate it as a VPP mechanism. Across real-world graph datasets, the mechanism provides substantial utility gains over existing Node-DP approaches in settings where VPP's participation-level privacy semantics are appropriate.
\end{enumerate}

\paragraph{Organisation} We present foundational and related work in Sec.~\ref{related-work}. Sec.~\ref {preliminaries} details our problem formulation and threat model. We propose \textit{Incidence-DP} and \textit{Vertex Participation Privacy} in Sec.~\ref{incidence-dp}. Evaluations are conducted in Sec.~\ref{applications-and-evaluations}. Future directions are discussed in Sec.~\ref{future-directions}, with conclusions in Sec.~\ref{conclusions}. Proofs and further details are provided in the appendices. To facilitate further research, we publicly release all source code and experimental results.\footnote{\label{fn:repo}\ifreview\url{https://github.com/ANONYMISED_FOR_REVIEW}\else\url{https://github.com/ndsi6382/VPP-EDNP}\fi}%

\section{Foundational and Related Work}\label{related-work}
\subsection{Differential Privacy on Graphs}
Differential Privacy~\cite{Dwork06} (DP) provides formal and quantifiable privacy guarantees for computations over sensitive datasets. Intuitively, outputs should be difficult to distinguish across neighbouring datasets, limiting inferable information about individual records. Since its inception, DP has been extended to a wide range of settings~\cite{Desfontaines20}, including on graphs to provide structural privacy.

\begin{definition}[Differential Privacy~\cite{Dwork06}]
A randomised algorithm $A : \mathcal{X} \to \mathcal{Y}$ is $\epsilon$-\textit{differentially private} if, for all neighbouring datasets $X,X' \in \mathcal{X}$ and all $Y \subseteq \mathcal{Y}$,
\begin{equation}\label{eq:differential-privacy}
    \Pr[A(X) \in Y]
    \le e^\epsilon \Pr[A(X') \in Y],
\end{equation}
\end{definition}\noindent
where $\epsilon>0$ is the privacy budget. The unit of difference permitted by the neighbouring relation is often called the \textit{privacy unit}. Smaller $\epsilon$ provides stronger privacy guarantees, generally at the cost of utility. For a query $f$, its global sensitivity is given by $\max_{X,X'} \|f(X)-f(X')\|$. Sensitivity determines the magnitude of noise many DP mechanisms require and therefore directly affects the privacy-utility trade-off. DP also provides several fundamental properties: under \textit{sequential composition}, $k$ mechanisms satisfying $\epsilon_1,\ldots,\epsilon_k$-DP satisfy $(\sum_{i=1}^k\epsilon_i)$-DP~\cite{Dwork14}; arbitrary data-independent \textit{post-processing} of an $\epsilon$-DP output preserves $\epsilon$-DP; and \textit{group privacy} extends DP guarantees from individual records to groups: if $A$ satisfies $\epsilon$-DP, then for a group of $k$ records, $A$ satisfies $k\epsilon$-DP.

\begin{definition}[Edge-Differential Privacy~\cite{Karwa11}]
    A randomised algorithm $A: \mathcal{G} \to \mathcal{Y}$ is $\epsilon$\textit{-edge-differentially private} if for all neighbouring graphs $G = (V, E)$, $G' = (V, E') \in \mathcal{G}$ and for all possible outputs $Y \subseteq \mathcal{Y}$, 
    \begin{equation}\label{eq:graph-dp}
        \text{Pr}[A(G) \in Y] \le e^\epsilon \text{Pr}[A(G') \in Y],
    \end{equation}
    where $G, G'$ are neighbouring graphs if $|E \triangle E'| = 1$. Intuitively, $G$ and $G'$ differ by exactly one edge addition or removal; however, the node set remains the same.
\end{definition}

\begin{definition}[Node-Differential Privacy~\cite{Kasiviswanathan13a}]
    A randomised algorithm $A: \mathcal{G} \to \mathcal{Y}$ is $\epsilon$\textit{-node-differentially private} if for all neighbouring graphs $G, G' \in \mathcal{G}$ and for all possible outputs $Y \subseteq \mathcal{Y}$, Eq.~\ref{eq:graph-dp} holds. $G = (V, E)$, $G' = (V', E')$ are neighbouring graphs if there exists some $V^* \subseteq V \cap V'$ such that\footnote{The notation $G[S]$ indicates an induced subgraph of $G$ given vertices $S \subseteq V$.} $G[V^*] = G'[V^*]$ and $\max(|V|, |V'|) - |V^*| = 1$. Intuitively, $G$ and $G'$ differ by exactly one node being added or removed. If removed, all incident edges are implicitly removed; if added, the node is connected by any number of edges within $\llbracket 0, |V|-1 \rrbracket$. Note that if a bounded-degree graph is assumed, neighbourhood sizes can be restricted to the range $\llbracket 0, \Delta \rrbracket$, where $\Delta$ is the assumed maximum degree.
\end{definition}

\subsection{Related Work}
DP has been extensively studied in the context of graph data, encompassing both query-answering and graph release settings. 
Prior work has largely focused on mechanisms satisfying either Edge-DP or Node-DP, with less attention to other notions, e.g., Vertex-/Edge-Attribute-DP~\cite{Blocki13} and Partition-DP~\cite{Task14}.

Edge-DP treats relationships as the protected unit and therefore does not directly protect whether a vertex participates in the graph. Node-DP, in contrast, defines neighbouring graphs by adding or removing a vertex together with all incident edges, thereby protecting vertex participation but also the complete incident neighbourhood. Because this provides a stronger privacy guarantee, Edge-DP typically permits a more favourable privacy-utility trade-off than Node-DP~\cite{DSilva26, Li23}. Nevertheless, Node-DP remains an important privacy objective for graphs, and several mechanisms have been proposed under this definition, including $\pi_e$ and $\pi_v$~\cite{Jian23} and PrivDPR~\cite{Zhang25}.
VPP targets a different structural change to Node-DP: whether a vertex participates, together with the incidences local to that vertex. Our incidence framework provides a common representation that lets us characterise these distinctions through differently structured incidence groups.

Prior work has introduced notions beyond Edge-DP and Node-DP. $k$-Edge-DP~\cite{Hay09} extends Edge-DP to changes involving up to $k$ full edges, regardless of where those edges occur in the graph. Incidence-DP instead takes a single vertex--edge incidence as the primitive protected unit and allows groups of incidences to be constrained by structural location. In particular, vertex-local incidence groups provide the participation-level semantics VPP requires.

Another relevant notion is Out-link Privacy~\cite{Task14}, which protects the outgoing relationships associated with a vertex while retaining the vertex itself in the graph. Its privacy target is therefore relationship participation rather than vertex participation, as neighbouring datasets differ in the set of outgoing links a vertex contributes, but not in whether that vertex is present. VPP instead protects whether the vertex itself participates in the graph, with the incidences local to that vertex. Thus, although both notions are participant-centred, they protect different structural facts.

The difficulty of preserving utility under Node-DP is widely recognised. Prior approaches aim to make Node-DP more tractable by reducing sensitivity through preprocessing (e.g., bounded-degree projections and truncations~\cite{Kasiviswanathan13a, Raskhodnikova16, Day16}), or restricted sensitivity analysis~\cite{Blocki13}. In contrast, we do not aim to reduce Node-DP's sensitivity; 
Incidence-DP and VPP induce different privacy notions altogether.

A smaller body of work explores DP mechanisms across different graph privacy notions. Hu et al.~\cite{Hu25} proposed a framework for constructing Node-DP mechanisms from Edge-DP mechanism building blocks. Brunet et al.~\cite{Brunet16} presented a matrix-based framework for DP graph releases that accommodates multiple privacy notions and calibrates noise to matrix-coefficient sensitivities. By contrast, our focus is on whether treating incidences as structural primitives yields a meaningful privacy objective overlooked by the Edge-DP/Node-DP dichotomy.

Overall, prior approaches do not address the privacy objective motivating this work: concealing whether a vertex participates in the graph without treating complete incident relationships as part of that vertex's protected contribution. VPP formalises this objective, while Incidence-DP provides the primitive structural unit from which its vertex-local neighbouring relation can be constructed.

\section{Preliminaries}\label{preliminaries}
\subsection{Problem Formulation}\label{preliminaries.problem-formulation}
Throughout this work, we conceptually separate vertices, which represent entity records, from edges, which represent relationship records. Rather than viewing an edge only as an endpoint pair $e=\{u,v\}$, we treat it as a relationship record linked to vertices through incidences. This lets us protect a vertex through its incidences without necessarily removing the underlying relationship record. The formal representation is introduced in Sec.~\ref{incidence-dp}; nevertheless, the intuition is useful here as it underlies the privacy objective considered in this work. We focus on privacy and utility derived from graph structure; we do not consider attribute privacy, and we assume all graph algorithms in this work depend only on graph structure and are therefore invariant under graph isomorphism.

Let $\mathcal{U}$ denote a universe of candidate entities, and let $V \subseteq \mathcal{U}$ denote the entities represented in the data. A key observation is that protecting whether an entity belongs to $V$ does not necessarily require treating every incident relationship record as part of that entity's protected contribution. For example, consider the communication network scenario presented in Sec.~\ref{introduction}. While an individual's representation in the network may itself be sensitive, preserving structural information about communication patterns can be important for analysing connectivity, collaboration, and information flow within organisations~\cite{Josephs24, Whetsell21}. In the incidence representation considered here, communication-event records are represented independently from the participant-to-relationship associations they contain; the latter are the incidences through which vertex participation is expressed. Edge-DP protects individual communication relationships but does not directly conceal whether an individual is represented in the graph, whereas Node-DP protects an individual together with their entire incident neighbourhood. Thus, protecting a single individual can require modifying all incident communication records, potentially obscuring precisely the structural patterns that motivate releasing the graph in the first place. This motivates a distinct privacy objective centred on vertex participation.

The central question motivating this work is: ``Can we protect whether a vertex participates in a graph without treating the complete relationship record of every incident edge as part of that vertex's protected contribution, and what utility gains are possible under such a model?'' This objective is not directly captured by existing graph privacy notions. Edge-DP does not directly protect whether an entity belongs to $V$, and Node-DP protects vertex participation together with the complete incident neighbourhood. While such protection may be appropriate in many settings, it can be stronger than needed when the privacy objective centres on vertices rather than the full incident relationship structure.

As we conceptually separate vertices from edges in the graph model, a natural classification of graph privacy notions emerges, based on which graph elements are included in their privacy units. The resulting classification is shown in Table~\ref{tab:combinations-of-privacy-in-graphs}. Note that this separation is not inherent in conventional graph representations, where edges are defined with respect to vertices; we later formalise this distinction through incidences. The table motivates the privacy objectives considered in this work. Illustrative comparisons of the resulting neighbouring datasets are shown in Figs.~\ref{fig:neighbouring-graphs}~and~\ref{fig:vertex-participation-neighbours}.

\begin{table}
    \setlength{\tabcolsep}{3pt}
    \centering
    \small
    \begin{tabular}{|>{\centering\arraybackslash}m{1.9cm}|>{\centering\arraybackslash}m{2.8cm}|>{\centering\arraybackslash}m{2.8cm}|}
    \hline                        & \textbf{Edges excluded from privacy unit} & \textbf{Edges included in privacy unit} \\
    \hline \textbf{Vertices excluded from privacy unit}  & No structural DP required   & Edge-DP~\cite{Karwa11} \\
    \hline \textbf{Vertices included in privacy unit} & \textcolor{teal}{\textbf{Vertex Participation Privacy}} & \makecell{Node-DP~\cite{Kasiviswanathan13a}} \\
    \hline
    \end{tabular}
    \caption{Conceptual classification of graph privacy notions based on whether vertices and (entire) edges belong to the protected unit. VPP occupies the setting where vertex participation is protected without requiring full protection of edges. This separation is formalised in Sec.~\ref{incidence-dp} through incidences.}
    \label{tab:combinations-of-privacy-in-graphs}
    \vspace{-4mm}
\end{table}

\subsection{Threat Model}\label{preliminaries.threat-model}
Consider the undirected graph $G = (V, E)$ and the candidate universe $\mathcal{U}$ defined above. The sensitive fact is whether a target $v \in \mathcal{U}$ belongs to $V$; both membership in $V$ and the cardinality of $V$ are treated as sensitive. The trusted curator holds $V$, which the mechanism does not release directly.

\paragraph{Curator} The data curator holds $G$ and applies a privacy-preserving mechanism to release information derived from it, such as graph statistics, query answers, or a sanitised graph representation. The curator's goal is to protect vertex participation while maintaining utility over the released structural information. 

\paragraph{Adversary} The adversary observes only the output of the curator's mechanism and may possess arbitrary auxiliary information, including: knowledge of the edge indexing or labelling scheme; knowledge of any public constraints imposed on the edge set; and background knowledge about entities in $\mathcal{U}$.
The adversary is assumed to be computationally unbounded, and their goal is to infer whether a target entity $v \in \mathcal{U}$ belongs to $V$.

A critical distinction separates this model from a naive interpretation of ``unprotected edges''. The adversary is not assumed to know the sensitive graph $G$, nor to observe an identified edge list over the true vertex set. Rather, relationship records are unprotected in the sense that the neighbouring relation does not require them to be perturbed merely because they are incident to a protected vertex. The privacy guarantee is therefore centred on vertex participation, while edge preservation is treated as a utility or modelling constraint. Thus, a relationship record may remain in the graph even when the participation of one of its associated vertices is protected.

Under this interpretation, relationship records and incidences are treated as separate structural objects. Relationship records may be preserved, constrained, or minimally perturbed, while the incidences induced by a protected vertex are themselves protected. Consequently, the existence of a relationship record does not necessarily disclose which entities participate in that record.

The distinction between VPP and Node-DP becomes particularly clear under the incidence representation. For a participating vertex $v$ of degree $d_v$, VPP protects the incidences local to $v$. By contrast, a Node-DP change removes $v$ and each complete incident relationship, changing both endpoint incidences associated with those relationships. The corresponding Node-DP change can therefore involve up to $2d_v$ incidence changes, compared with the $d_v$ vertex-local incidences associated with $v$ under VPP.

Under VPP, the protected fact is whether an entity is represented as a participating vertex in the graph. An entity's participation is represented separately from its incident relationships, so the privacy model also covers isolated participating vertices. For participating vertices with incident relationships, the associated vertex-local incidences are protected as part of the VPP neighbouring change. In an unbounded formulation, the mechanism must additionally account for changes in vertex-set cardinality. Relationship records may persist, but the way a protected vertex is associated with those records is concealed.

\vspace{-1mm}

\section{Incidence Differential Privacy}\label{incidence-dp}
The motivating question from Sec.~\ref{preliminaries.problem-formulation} asks how to protect vertex participation without automatically treating every incident relationship record as part of the protected contribution. We therefore formalise this intuition by treating incidences as an intermediate structural unit between vertices and relationships. Relationship records are determined by their endpoint incidences, while a vertex's structural role is determined by its incidence pattern across the relationship set. Incidences therefore provide a natural mechanism for separating vertex participation from complete relationship records and enable protection to be applied to vertex-edge interactions through which participation is expressed. 

After formalising Incidence-DP, we characterise the classes of graph queries for which the incidence representation is applicable. We then identify those that benefit in practice and develop a framework for graph release under Incidence-DP. Finally, we extend Incidence-DP through group privacy and use the resulting construction to define VPP.

\vspace{-1mm}

\subsection{Formalisation}\label{incidence-dp.formalisation}

\paragraph{Data Model} Let $\mathcal{U}$ denote the universe of candidate entities, and let $\mathcal{R}$ denote a universe of relationship record identifiers. Within a graph $G = (V, E)$, let $V \subseteq \mathcal U$ denote the participating entities and let $E \subseteq \mathcal{R}$ denote the relationship records. We assume that relationship record identifiers are stable across neighbouring datasets. Following the incidence-function formulation of graphs~\cite{Bondy08}, let $\psi(e) \subseteq V$ denote the set of endpoints associated with relationship record $e$. We define the incidence representation of $G$ as $\text{Inc}(G) = \{ (v,e) \mid v \in V,\ e \in E,\ v \in \psi(e) \}$. For simple undirected graphs, each relationship record induces exactly two incidences, one for each endpoint. Consequently, relationship records and vertex participation can be represented separately: relationship records are identified by elements of $E$, while participation is expressed through the incidences in $\text{Inc}(G)$. Relationship records with no incidences are considered absent and do not belong to $E$. Thus, a full-edge becomes a half-edge after one incidence deletion, and the second incidence deletion removes the relationship record entirely. View this representation as a modelling convenience for formalising privacy. It does not alter the underlying graph semantics, but makes explicit the distinction between relationship records and the incidences through which entities participate.

\begin{definition}[Incidence-Differential Privacy]
A randomised algorithm $A: \mathcal{H} \to \mathcal{Y}$ is $\epsilon$\textit{-incidence-differentially private} if for all neighbouring datasets $G, G' \in \mathcal{H}$ and for all possible outputs $Y \subseteq \mathcal{Y}$, Eq.~\ref{eq:graph-dp} holds. $G, G'$ are neighbouring datasets if $|\text{Inc}(G) \triangle \text{Inc}(G')| = 1$, i.e., $G$ and $G'$ differ by the addition or removal of one \textit{incidence}.
\end{definition}

\paragraph{Neighbouring Relation} Let $\mathcal{G}$ denote the family of (valid) graphs. If $G, G' \in \mathcal{G}$, then it cannot be that $|\text{Inc}(G) \triangle \text{Inc}(G')| = 1$, because $\text{Inc}(G)$ is always a set of size $2|E|$, i.e. an odd number of incidences is not possible. Contrapositively, if $|\text{Inc}(G) \triangle \text{Inc}(G')| = 1$, then at least one of $G$ and $G'$ is not a simple graph. Thus, the domain $\mathcal{H}$ cannot be the family of standard graphs $\mathcal{G}$. Rather, it must be a looser family of relational structures $\mathcal{H} \supset \mathcal{G}$ that also includes graphs with ``half-edges'', i.e., edges with an undefined endpoint~\cite{Bollobas80}. %

\begin{figure}
    \centering
    \begin{tikzpicture}
      \def\nodesize{4.5pt}
      \def\hubsize{5}
      \def\xsep{2.2}
      \def\ysep{2.8}
    \begin{scope}[shift={(0,0)}]
      \node[circle, thick, draw, inner sep=\nodesize] (C) at (0,0) {};
      \foreach \i in {1,...,\hubsize} {
        \node[circle, thick, draw, inner sep=\nodesize] (N\i)
          at ({360/\hubsize*(\i-1)}:0.75cm) {};
        \draw[thick] (C) -- (N\i);
      }
      \draw[thick] (N2) -- (N1);
      \draw[thick] (N2) -- (N3);
      \draw[thick] (N2) to[bend left=15] (N5);
      \draw[thick] (N4) -- (N5);
    \end{scope}

    \begin{scope}[shift={(\xsep,0)}]
      \node[circle, thick, draw, inner sep=\nodesize] (C) at (0,0) {};
      \foreach \i in {1,...,\hubsize} {
        \node[circle, thick, draw, inner sep=\nodesize] (N\i)
          at ({360/\hubsize*(\i-1)}:0.75cm) {};
        \ifnum\i=1
        \else \draw[thick] (C) -- (N\i);
        \fi
      }
      \draw[thick] (N2) -- (N1);
      \draw[thick] (N2) -- (N3);
      \draw[thick] (N2) to[bend left=15] (N5);
      \draw[thick] (N4) -- (N5);  
    \end{scope}

    \begin{scope}[shift={(2*\xsep,0)}]
      \foreach \i in {1,...,\hubsize} {
        \node[circle, thick, draw, inner sep=\nodesize] (N\i)
          at ({360/\hubsize*(\i-1)}:0.75cm) {};
      }
      \draw[thick] (N2) -- (N1);
      \draw[thick] (N2) -- (N3);
      \draw[thick] (N2) to[bend left=15] (N5);
      \draw[thick] (N4) -- (N5);
    \end{scope}

    \begin{scope}[shift={(3*\xsep,0)}]
      \node[circle, thick, draw, inner sep=\nodesize] (C) at (0,0) {};
      \foreach \i in {1,...,\hubsize} {
        \node[circle, thick, draw, inner sep=\nodesize] (N\i)
            at ({360/\hubsize*(\i-1)}:0.75cm) {};
        \ifnum\i=1
        \else
            \draw[thick] (C) -- (N\i);
        \fi
      }
      \draw[thick] (N2) -- (N1);
      \draw[thick] (N2) -- (N3);
      \draw[thick] (N2) to[bend left=15] (N5);
      \draw[thick] (N4) -- (N5);
      \draw[thick] (N1) -- ++(0,-0.5cm);
    \end{scope}
    \end{tikzpicture}
    \caption{Examples of neighbouring datasets for various DP notions. Left to right: a fixed graph; then Edge-DP, Node-DP, and Incidence-DP neighbours to this fixed graph.}
    \label{fig:neighbouring-graphs}
    \vspace{-1mm}
\end{figure}
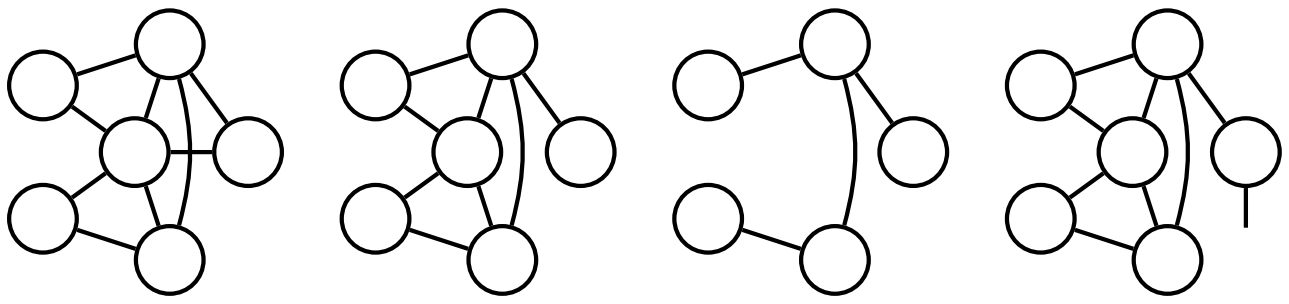

Consider the graph model of the neighbouring relation~\cite{Kifer11}, where each vertex represents a dataset over the universe $\mathcal{H}$, and an edge exists between two vertices if they represent neighbouring datasets. %
Note that this is bipartite under the partition induced by the parity of the incidence set cardinality; thus, all neighbours of $G \in \mathcal{G}$ are $G' \in \mathcal{H}\setminus\mathcal{G}$.
Fig.~\ref{fig:neighbouring-graphs} compares examples of neighbouring datasets under Incidence-DP, Edge-DP, and Node-DP.

\paragraph{Semantic Interpretation} Hence, we can achieve the practical objective of providing a sensitive dataset $G \in \mathcal{G}$ as input to an Incidence-DP mechanism. However, this necessitates that all neighbouring datasets $G' \in \mathcal{H}\setminus\mathcal{G}$ are graphs with half-edges. Semantically, indistinguishability is provided between a graph dataset from $\mathcal{G}$ and the datasets represented by its neighbourhood in the bipartite relation graph, all from $\mathcal{H}\setminus\mathcal{G}$.

We also consider what it means, in real-world terms, to apply privacy across a set of graph incidences. If an incidence exists between a vertex and an edge, then we say that the vertex \textit{participates} in an edge (relationship). Likewise, the presence of the same incidence means that an edge (relationship) \textit{involves} a vertex. Incidence-DP then independently protects a vertex's participation in each edge, or equivalently, an edge's involvement with each vertex.

This contrasts with Edge-DP and Node-DP, which fundamentally protect different units of graph data. As shown in Fig.~\ref{fig:neighbouring-graphs}, Edge-DP protects one edge at a time, while Node-DP protects a vertex plus all incident edges. Incidence-DP, by contrast, protects the coupling of a vertex to an incident edge.

\subsection{Mechanism Design}\label{incidence-dp.mechanism-design}
While the Incidence-DP definition is not inherently problematic, its peculiarities create several mechanism-design issues, which we address here. It is fair and standard to assume that all graph algorithms (queries, analytics, mining tasks) expect a graph from $\mathcal{G} \subset \mathcal{H}$ as input. However, as mentioned in Sec.~\ref{incidence-dp.formalisation}, given an input $G \in \mathcal{G} \subset \mathcal{H}$, it is guaranteed that every neighbouring dataset is some $G' \in \mathcal{H} \setminus \mathcal{G}$. This has a number of ramifications: such tasks may not be well-defined over $\mathcal{H}$, making them not directly feasible for instances from $\mathcal{H}\setminus\mathcal{G}$; since at least one of $G, G'$ is in $\mathcal{H}\setminus\mathcal{G}$, sensitivity computation on such tasks is not directly feasible without further adaptation; and outputs on $\mathcal{H} \setminus \mathcal{G}$ may be semantically undefined, yet we ultimately seek results interpretable in terms of $\mathcal{G}$.
We aim to characterise and identify the queries that are well-suited to this privacy notion.

To examine the behaviour of various queries in this setting, we must first establish a way to reason about graphs as members of $\mathcal{H}$ rather than in the standard interpretation within $\mathcal{G}$. Let $G = (V, E, s_1, s_2)$ represent a graph, where $s_1,s_2: E \rightharpoonup V$ are partial functions, forming an unordered pair (i.e., there is no semantic difference between $s_1$ and $s_2$), each assigning an edge to one of its endpoint vertices. Edges for which both $s_1(e)\downarrow$ and $s_2(e)\downarrow$ are \textit{full-edges}; all others are \textit{half-edges}. We denote the \textit{full-edge} set as $E_F(G) = \{e \in E \mid s_1(e)\downarrow \wedge s_2(e)\downarrow \}$, the \textit{total degree} of a vertex $v$ as $d_v^T = |\{(v, e) \in \text{Inc}(G)\}|$, and the \textit{full-edge degree} of a vertex $v$ as $d_v^F = |\{e \in E_F \mid s_i(e) = v \text{ for some } i \in \{1, 2\}\}|$.

\subsubsection{What Queries are Directly Feasible?}\label{incidence-dp.mechanism-design.what-queries-are-feasible}
A graph algorithm $Q$ is well-defined over $\mathcal{H}$ if and only if its specification never requires any $s_i(e) \notin V$ to be evaluated. Conversely, $Q$ is ill-defined over $\mathcal{H}$ if there exists some half-edge $h$ such that the correctness proof or termination condition for $Q$ depends on $s_i(e) \in V \text{ for both } i \in \{1, 2\}$. Algorithms whose output can be expressed as a function of the incidence relation $\text{Inc}(G) = \{(v, e) \mid e \in E, s_i(e) = v \in V \text{ for some } i \in \{1, 2\}\}$ are well-defined over $\mathcal{H}$, thus one could design some Incidence-DP mechanism $A$, using $Q$ as utility measure.

A natural way to handle ill-defined queries is to project. A graph with half-edges may be projected to a standard graph by discarding all half-edges. Formally, the projection $P: \mathcal{H} \to \mathcal{G}$ is defined by $P(G) = (V, E_F, s_1|_{E_F}, s_2|_{E_F})$. A graph algorithm $Q$ admits a well-defined reformulation via $P$ if and only if $Q$ is invariant under $P$, i.e., $Q(G) = Q(P(G))$ for all $G \in \mathcal{H}$. Algorithms whose outputs can be expressed as a function of the adjacency relation $\text{Adj}(G) = \{\{u, v\} \mid \exists e \in E_F(G): \{s_1(e), s_2(e)\} = \{u, v\}\}$ are not directly well-defined on $\mathcal{H}$, but their answers are recoverable via $P$ since $\text{Adj}(G) = \text{Adj}(P(G))$ (because $E_F$ and $s_i|_{E_F}$ are identical in $G$ and $P(G)$). In this case, $Q$ may be evaluated as $Q(P(G))$ without modification, and one can design an Incidence-DP mechanism $A$ with respect to $Q(P(G))$. Many path- and traversal-based algorithms, for example, are suitable for this approach, since their semantics are defined entirely in terms of the adjacency of fully-incident edges.

The remaining algorithms are ones whose outputs cannot be expressed by either $\text{Inc}(G)$ or $\text{Adj}(G)$. This occurs when half-edges are simultaneously relevant to the answer and impossible to handle via $\text{Inc}(G)$. The latter cannot hold for combinatorial queries, since $\text{Inc}(G)$ captures all defined incidence information; thus these queries require more than only combinatorial structure; specifically, these form a relatively narrow category of algorithms that require a global consistency constraint between two derived objects that half-edges make unsatisfiable, such as the constraint $D_{ii} = \sum_j A_{ij}$ for Laplacians. These queries are thus not directly feasible without further extensions outside the scope of this work. Examples include Laplacian spectral queries and random walk-based queries.

Thus, three distinct characterisations of queries emerge: (a) incidence-defined queries; (b) queries that are invariant under $P$; and (c) those remaining. We henceforth restrict our attention to queries belonging to (a) or (b).

\subsubsection{What Queries are Advantageous?}\label{incidence-dp.mechanism-design.what-queries-are-advantageous}
A separate but important direction identifies which queries provide a utility advantage under Incidence-DP compared with standard Edge-DP. It is important to classify these queries because destroying a full-edge into a half-edge destroys adjacency (as does removing an edge in Edge-DP), and completing a half-edge into a full-edge creates adjacency (as does adding an edge in Edge-DP). This complicates sensitivities for algorithms that do not naturally handle half-edges, where the algorithm may not distinguish between adding or removing half-edges and adding or removing full edges. The global edge and incidence sensitivities, written as $|\delta Q|$ for $Q$, are respectively defined as:
\begin{equation*}
    |\delta_\text{edge}Q| = \sup_{\substack{G, G' \in \mathcal{G} \\ G \sim G'}}
    |Q(G)-Q(G')|, \hspace{0.8em} |\delta_\text{inc}Q| = \sup_{\substack{G, G' \in \mathcal{H} \\ G\sim G'}}
    |Q(G) - Q(G')|
\end{equation*}
where for queries whose domain is strictly $\mathcal{G}$, $Q$ is replaced by $Q \circ P$.

For a fixed $G$ and edge $e = \{u, v\} \in E_F$, denote $G^{-e}$ as the graph with $e$ deleted, and $G_e^{-w}$ as the graph with endpoint $w \in \{u, v\}$ removed from $e$, leaving a half-edge. The local changes are then:
\begin{equation*}
    \delta_\text{edge}(G, e) = |Q(G) - Q(G^{-e})|, \hspace{0.8em} \delta_\text{inc}(G, e, w) = |Q(G) - Q(G_e^{-w})|.
\end{equation*}
Since $G^{-e}$ is reachable from $G$ by two successive incidence deletions, it lies at an incidence distance of 2 from $G$. By the triangle inequality through $G_e^{-w}$, we have $|\delta_\text{edge}Q| \le 2|\delta_\text{inc}Q|$ for all $Q$.
\begin{definition}
    A query $Q$ is \textit{non-disadvantageous} if for every edge $e = \{u, v\}$ and both endpoints $w \in e$, 
    \begin{equation*}
    \begin{split}
        |Q(G) - Q(G_e^{-w})| \le |Q(G) - Q(G^{-e})|, \\ 
        |Q(G_e^{-w}) - Q(G^{-e})| \le |Q(G) - Q(G^{-e})|.
    \end{split}
    \end{equation*}
    A \textit{non-disadvantageous} query satisfies $|\delta_\text{inc} Q| \le |\delta_\text{edge} Q|$.
\end{definition}
A similar argument applies to the additive case. Therefore, for non-disadvantageous queries, $\frac{1}{2}|\delta_{\text{edge}}Q| \le |\delta_\text{inc}Q| \le |\delta_{\text{edge}}Q|$. Consequently, non-disadvantageous queries may realise varying degrees of utility advantage under Incidence-DP depending on how they respond to partial incidence modifications. Three broad subclasses are particularly relevant:
\begin{enumerate}[leftmargin=*, label=(\alph*)] 
    \item \textit{$E_F$-determined:} $Q$ depends only on $E_F$, i.e. $Q(G) = Q(P(G'))$ whenever $E_F(G) = E_F(G')$. Such queries do not distinguish half-edges and therefore remain unchanged until a complete relationship forms or is destroyed. Thus, $|\delta_\text{inc}Q| = |\delta_\text{edge}Q|$, providing no practical utility advantage.

    \item \textit{Incidence-decomposable:} $Q$ is incidence-decomposable if for every edge $e = \{u, v\}$, we have that $\delta_{\text{edge}}(G,e) = \delta_{\text{inc}}(G,e,u) + \delta_\text{inc}(G,e,v)$, and $\delta_\text{inc}(G,e,u) = \delta_\text{inc}(G,e,v)$. Here, the effect of an edge perturbation decomposes into two symmetric incidence contributions. Thus, for every admissible edge-level perturbation, $\delta_\text{inc}(G, e, v) = \frac{1}{2} \delta_\text{edge}(G, e)$. These queries therefore admit the maximum possible pointwise sensitivity reduction permitted by the bounds above.
    
    \item \textit{Mixed:} $Q$ depends on both completed relationships and partial incidence structure; neither the edge-level nor the incidence-level component dominates the sensitivity entirely, yielding an intermediate advantage within the range established above.
\end{enumerate}

The bounds for the characterisations above require that the query satisfies \textit{non-disadvantageousness}. Although disadvantageous queries exist, they typically rely on artifacts of the incidence representation itself (e.g., half-edge counts) rather than structural statistics typically used in graph analysis. Of these, queries of interest depend on $\text{Inc}(G)$ (i.e., incidence-decomposable or mixed), as they may offer a utility advantage over standard privacy notions. Examples include degree sequences, joint degree distributions, assortativities, and functions of the vertex cover and $k$-core decomposition.

Queries that are $E_F$-determined are still directly feasible, although we do not expect a utility advantage since their algorithms do not distinguish between: (a) full-edges being demoted to half-edges in the incidence setting and full edges being deleted in the edge setting; and (b) half-edges being promoted to full-edges in the incidence setting and full edges being added in the edge setting.

\subsubsection{Designing Release Mechanisms}\label{incidence-dp.mechanism-design.release-mechanisms}
Another common class of DP mechanisms aims to publish a perturbed version of the sensitive dataset, rather than privatised answers to specific queries~\cite{Li23, DSilva26}. In addition to enabling applications that require full-dataset formats (e.g. GNNs, databases), such methods also allow arbitrary queries to be applied to their DP-protected output. Such queries need not be $\text{Inc}(G)$- or $\text{Adj}(G)$-expressible, incidence-decomposable, or mixed; nor do corresponding query-specific DP mechanisms need to be designed for them, as the output of the release mechanism is DP-protected, and all subsequent queries incur no additional privacy loss due to the post-processing property~\cite{Dwork06}. Note, this contrasts with executing DP queries that instead require another access to the input (non-DP-protected) graph; this incurs additional privacy loss and composes with previous accesses (e.g., additively, under sequential composition).

The utility of these potential queries on DP-protected outputs of release mechanisms depends on their alignment with the utility measures used in the DP-release mechanism itself, which are still subject to the constraints outlined in previous subsections. We discuss this in Sec.~\ref{applications-and-evaluations}; for the rest of this section, we outline a general framework for designing Incidence-DP release mechanisms.

As in the query setting, we need a way to manage the domain of $\mathcal{H}$ while inputs come from $\mathcal{G}$. We first define some preliminary operations. Denote $S_\mathcal{G}: \mathcal{G} \to \mathcal{S} \subset \mathcal{G}$ as the \textit{edge subdivision} procedure, and note the correspondence between $G$ and the resultant bipartite graph $S_\mathcal{G}(G)$. By construction, each edge $(u,v) \in E$ in $G$ is encoded by the vertex $x_{u,v} \in W$ in $S_\mathcal{G}(G)$. Also, each incidence $(u, e) \in \text{Inc}(G)$ where $u, v \in \psi(e)$, is encoded by the edge $(u, x_{u,v}) \in E'$ in $S_\mathcal{G}(G)$. Here, the construction $S_\mathcal{G}(G)$ is known as the Levi graph~\cite{Levi42}, which expresses the incidence structure of a given graph $G$~\cite{Grunbaum09}. The correspondence is bidirectional; thus, incidences in $G$ are represented entirely by edges in $S_\mathcal{G}(G)$. This also means that an inverse operation $S_\mathcal{G}^{-1}$ exists, called \textit{edge merging}. These procedures can also be adapted to graphs with half-edges: $S_\mathcal{H}: \mathcal{H} \to \mathcal{S'} \subset \mathcal{G}$ for subdivision, and $S_\mathcal{H}^{-1}: \mathcal{S'} \to \mathcal{H}$ for merging. Here, the correspondence remains bidirectional between incidences in $G$ and edges in $S_\mathcal{H}(G)$. Edge merging also preserves the data model: incidence-free relationship records correspond to isolated vertices in the subdivided construction. Since no edges are merged across isolated vertices, these vertices are not encoded in the output and thus remain absent. The full definitions for these procedures are provided in App.~\ref{appendix.edge-subdivision-and-merging}.

Note that $S_\mathcal{H}(G), S_\mathcal{H}(G') \in \mathcal{G}$. Let $B$ be an Edge-DP release mechanism where synthetic edges are restricted to being bipartite, i.e., in $V \times W$. Formally, $B: \mathcal{S}_\mathcal{H} \to \mathcal{Z}$ is Bipartite-Edge-DP if for all neighbouring $G, G' \in \mathcal{S}$ and all possible outputs $Z \subseteq \mathcal{Z}$,
\begin{equation*}
    \text{Pr}[B(G) \in Z] \le e^\epsilon \text{Pr}[B(G') \in Z],
\end{equation*}
where $G, G'$ are neighbouring if they differ by the addition or removal of one bipartite edge. Since $\text{Inc}(G) \Leftrightarrow E' \text{ in } S_\mathcal{H}(G)$, we have that $B$ is $\epsilon$-Incidence-DP with respect to $G$. Thus, these mechanisms can now be arranged such that neighbouring datasets in the original space, $G, G' \in \mathcal{H}$, can be transformed so that $S_\mathcal{H}(G), S_\mathcal{H}(G') \in \mathcal{G}$ can be used as valid neighbouring datasets for some mechanism $B$. With all the above defined, DP holds if:
\begin{equation*}
    \text{Pr}[B(S(G)) \in Z] \le e^\epsilon \text{Pr}[B(S(G')) \in Z].
\end{equation*}
To complete the pipeline, and noting that we have the data-independent operations $S_\mathcal{G}, S_\mathcal{H}$, and their inverses, we output the synthetic graph $G^* = (S_\mathcal{G}^{-1} \circ B \circ S_\mathcal{H})(G)$.

We still need to design $B$. To generate a utility-preserving graph from $\mathcal{S}$ under Bipartite-Edge-DP, a new edge set $E'$ must be privately sampled according to some utility metric. Furthermore, we require $\mathcal{Z} = \mathcal{S}$ so that $S_\mathcal{G}^{-1}$ can be invoked as a post-processor. Given these constraints, we adapt and reframe an existing principled approach, which we summarise as a \textit{measure-then-project} paradigm. Rather than attempting to directly generate private data, the procedure operates in two stages:
\begin{enumerate}[leftmargin=*]
    \item \textit{Measure:} Compute a DP measurement on an input dataset $G$ via an $\epsilon$-Incidence DP mechanism $A$ with privacy budget $\epsilon$, obtaining a privatised summary $A_\epsilon(G)$ (e.g. a noisy histogram or vector of noisy marginals); then
    \item \textit{Project:} Find and output a synthetic dataset $G^* = \linebreak \arg\min_C d(A_{\infty}(C), A_{\epsilon}(G))$, where $d$ represents an appropriately chosen distance function, and conceptually, $A_{\infty}$ refers to a noiseless measurement on the randomly sampled $C$.
\end{enumerate}

Since $G^*$ is a deterministic function of the already-privatised summary $A_\epsilon(G)$, the projection step incurs no additional privacy cost by the post-processing theorem~\cite{Dwork06}, and the end-to-end privacy guarantee is inherited from $A_\epsilon$. This separation of steps (privatisation and optimisation) relates to several practical synthetic data algorithms~\cite{Hardt10, Hardt12, McKenna22}. Its main advantage is that we can add multiple constraints at the projection stage without affecting privatisation.

We adapt the \textit{measure-then-project} paradigm for Incidence-DP graph release in Alg.~\ref{alg:incidence-dp-graph-release}. In it, our Bipartite-Edge-DP mechanism $B$ results from a \textit{measure} step using another DP mechanism $A$ and a \textit{projection} step consisting of the constrained optimisation problem. In particular, $A_\epsilon(G)$ can be computed once and stored, proposals of $C$ are independent of the original edge-set $E$, and optimising $C$ is performed only with respect to the already-privatised value $A_\epsilon(G)$; thus, post-processing holds. Additionally, the constraint that $\mathcal{Z} = \mathcal{S}$ is enforced by constraining all vertices in $W$ to degree-$2$, ensuring the sampled edge-set induces a graph in the domain of $S_\mathcal{G}^{-1}$. The output of Alg.~\ref{alg:incidence-dp-graph-release} is a standard graph $G^* \in \mathcal{G}$ that can then either be released or to which an unlimited number of non-DP queries can be applied, regardless of their query category.
\SetKwProg{CustomBlock}{\relax}{}{end}%
\SetKw{EndCustomBlock}{}%
\begin{algorithm}
    \small
    \LinesNumbered
    \caption{Incidence-based DP graph release framework}\label{alg:incidence-dp-graph-release}
    \KwIn{Graph $G = (V, E)$, DP mechanism $A$, privacy budget $\epsilon$, distance function $d$.}
    \KwOut{Privatised graph $G^*$.}
    $G' \gets S_\mathcal{H}(G) = (V \cup W, E')$\;
    \CustomBlock{$E' \gets C^* \subseteq V \times W$, \textnormal{where} $C^*$ \textnormal{is sampled such that:}}{
        $C^* = \arg\min_{C \subseteq V \times W} d(A_{\infty}(S_\mathcal{G}^{-1}((V \cup W, C))), A_{\epsilon}(G))$\;
        $\forall v \in W: d_v = 2$\;
    }
    $G^* \gets S_\mathcal{G}^{-1}((V \cup W, E'))$\;
    \Return{$G^*$}
\end{algorithm}

To emphasise, this is a proposed general framework for releasing graph datasets that satisfy Incidence-DP. It is not intended as the sole approach to designing such mechanisms; rather, it illustrates the principal components and assumptions underlying any such mechanism, independent of application-specific requirements. For example, the framework's computational efficiency would typically be bottlenecked by the optimisation method adopted.

Furthermore, as mentioned above, the utility measure on which $A$ is based must still be directly feasible. If the measure is not advantageous, then we cannot expect any further utility than with a standard Edge-DP notion. If the desired measure is not directly feasible, we must compromise by adopting one that is; in this case, heuristically selecting one with high signal overlap with the intended measure is best. Then we can run the intended query on the privatised output. We explore these threads in Sec.~\ref{applications-and-evaluations}.

\vspace{2mm}

\subsection{Group Parameterisation}\label{incidence-dp.group-parameterisation}
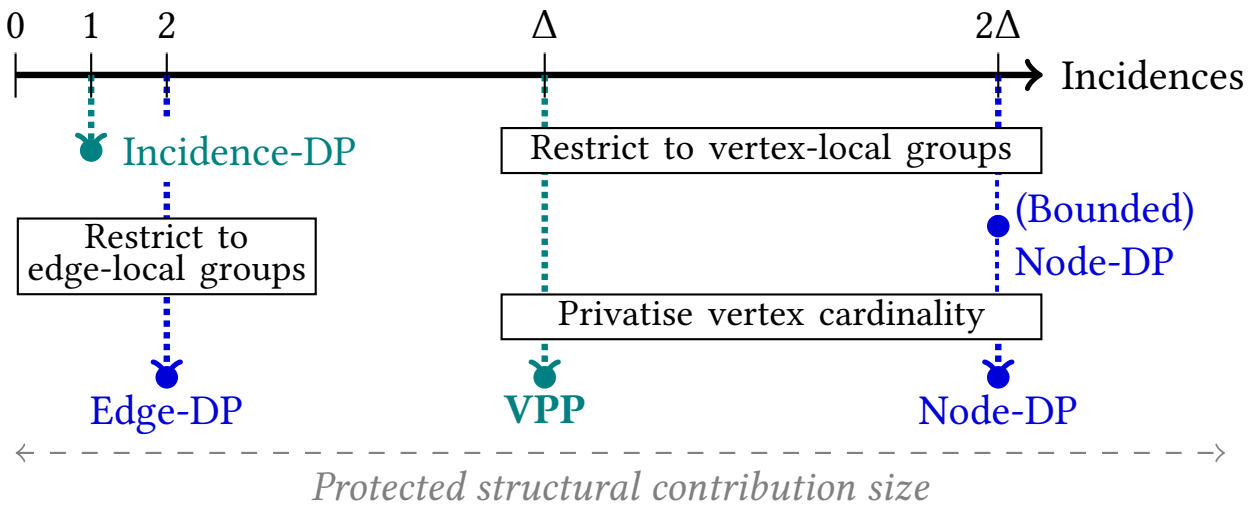
\begin{figure}
    \centering
    \begin{tikzpicture}[
          every node/.style={font=\small},
          tick/.style={thin, black}
        ]
        \def\axislen{0.8\columnwidth}      %
        \def\xmin{0}         %
        \def\yA{2.5}         %
        \def\yB{2.0}         %
        \def\yC{1.5}         %
        \def\yD{1.0}
        \def\yE{0.5}
        \def\tickht{0.15}    %
        
        \draw[->, very thick] (\xmin, \yA) -- (\axislen+0.4, \yA) node[right] {Incidences};
        \draw[<->, gray, dashed] (\xmin, 0) -- (8, 0);
            \node[gray, anchor=north] at (4, 0) {\textit{Protected structural contribution size}};

        \def\x{1} \def\lbl{Edge-DP} \def\clr{blue!85!black}
        \draw[->, \clr, very thick, densely dotted] (\x, \yA) -- (\x, \yE);
            \node[\clr, below, align=left, anchor=north] at (\x, \yE) {\lbl};
            \node[circle, fill, inner sep=1.5pt, \clr] at (\x, \yE) {};

        \def\x{6.5} \def\lbl{Node-DP} \def\clr{blue!85!black}
        \draw[->, \clr, very thick, densely dotted] (\x, \yA) -- (\x, \yE);
            \node[\clr, below, align=left, anchor=west, fill=white] at (\x, \yC-0.05) {(Bounded)\\Node-DP};
            \node[circle, fill, inner sep=1.5pt, \clr] at (\x, \yC) {};
            
            \node[\clr, below, align=left] at (\x, \yE) {Node-DP};
            \node[circle, fill, inner sep=1.5pt, \clr] at (\x, \yE) {};

        \def\x{3.5} \def\clr{teal}
        \draw[->, \clr, very thick, densely dotted] (\x, \yA) -- (\x, \yE);

            \node[\clr, below, align=left, fill=white] at (\x, \yE) {\textbf{VPP}};
            \node[circle, fill, inner sep=1.5pt, \clr] at (\x, \yE) {};

        \def\x{0.5} \def\lbl{Incidence-DP} \def\clr{teal}
        \draw[->, teal, very thick, densely dotted] (\x, \yA) -- (\x, \yB);
            \node[\clr, below, align=left, anchor=west, fill=white] at (\x+0.1, \yB) {Incidence-DP};
            \node[circle, fill, inner sep=1.5pt, \clr] at (\x, \yB) {};

        \node[draw, fill=white, rectangle, inner sep=1pt, text width=3.5cm, align=center] at (5, \yB) {\footnotesize Restrict to vertex-local groups};
        \node[draw, fill=white, rectangle, inner sep=1pt, text width=3.5cm, align=center] at (5, \yD-0.1) {\footnotesize Privatise vertex cardinality};

        \node[draw, fill=white, rectangle, inner sep=1pt, text width=1.9cm, align=center] at (1, \yC-0.2) {\footnotesize\setlength{\baselineskip}{6pt}Restrict to edge-local groups\par};

        \foreach \x/\lbl in {0/0, 0.5/1, 1/2, 3.5/$\Delta$, 6.5/$2\Delta$} {
          \draw[tick] (\x, \yA+\tickht) -- (\x, \yA-\tickht)
            node[above, yshift=8pt, fill=white, fill opacity=0.5, text opacity=1] {\lbl};
        }
        
    \end{tikzpicture}
    \vspace{-2mm}
    \caption{Structural information protected by the neighbouring relation induced by parameterised Incidence-DP, and the recovery of other graph privacy notions.}
    \label{fig:idp-group-privacy}
\end{figure}

Group privacy provides a standard way to extend a record-level DP guarantee to groups of records.
This is useful for incidence privacy because incidences form a structural representation that sits between edges and vertices, providing a unit from which edge and vertex structural changes can be assembled, as shown in Fig.~\ref{fig:idp-group-privacy}.

Applying group privacy to Incidence-DP with $k=2$ protects the presence of any pair of incidences, including those that constitute edges. Since each edge in a simple undirected graph is specified by exactly two endpoint incidences, applying $\epsilon$-Incidence-DP yields a level of protection that implies the guarantee of $2\epsilon$-Edge-DP.

However, this implication is one-sided. To recover true equivalence to existing graph DP notions, we must replicate the defined neighbouring relation through incidences. As with scaling group sizes, we also require structural constraints, i.e., restricting where groups of incidences can occur.

\begin{proposition}[Recovery of the Edge-DP Neighbouring Relation]\label{prop:recovery-of-edge-dp}
Incidence-DP instantiated with group size $k=2$, where groups are restricted to contain exactly two incidences of the same edge, recovers the Edge-DP neighbouring relation. 
\hfill\hyperref[proof:recovery-of-edge-dp]{Proof in App. A.}
\end{proposition}
Thus, an $\epsilon$-Incidence-DP mechanism instantiated in this manner is equivalent to $2\epsilon$-Edge-DP.

Translating this to vertex-level privacy is problematic. While edges can be represented by the incidence set and vice versa, the same is not true for vertices and incidences, since isolated vertices have no incidences and thus cannot be represented in the incidence set. Nevertheless, the incidence set completely characterises the non-isolated subgraph. Since the number of non-isolated vertices is recoverable from the incidence set, pairing $\text{Inc}(G)$ with the total vertex count $|V|$ suffices to recover the number of isolated vertices. Hence, the representation $R(G) = (\text{Inc}(G), |V|)$ uniquely characterises $G$, up to graph isomorphism. %

Under Node-DP, removing a vertex $v$ of degree $d_v$ with all incident edges affects $2d_v$ incidences, since each affected edge contains one incidence at the removed vertex and another at the other endpoint. Hence, if we assume an upper bound on the maximum degree $\Delta$, group privacy with $k=2\Delta$ protects the incidence changes induced by any vertex with degree at most $\Delta$. Without such a bound, the worst-case choice is $k=2(|V|-1)$. We must also account for the removal itself; the vertex count changes by 1. This also accounts for the addition or removal of isolated vertices.

\begin{proposition}[Recovery of the Node-DP Neighbouring Relation]\label{prop:recovery-of-node-dp} 
Let $R(G) = (\text{Inc}(G), |V|)$. Two graph representations $R(G)$ and $R(G')$ are neighbouring if they differ by: 
\begin{enumerate}[leftmargin=*]
    \item the addition or removal of all incidences induced by the edges incident to a single vertex; and
    \item a change of 1 in the vertex count.
\end{enumerate}
Then $G$ and $G'$ are neighbours under Node-DP iff $R(G)$ and $R(G')$ are neighbouring. Incidence-DP instantiated with group size $k=2\Delta$, where groups are restricted to the incidences of all edges incident to the same vertex, with a private release of $|V|$ under the neighbouring relation $|V| \sim |V|\pm 1$, recovers the Node-DP neighbouring relation.
\hfill\hyperref[proof:recovery-of-node-dp]{Proof in App. A.}
\end{proposition}
Thus, the sequential composition of a $\epsilon_1$-DP private vertex count and an $\epsilon_2$-Incidence-DP mechanism instantiated in this manner is equivalent to $(\epsilon_1 + 2\Delta \epsilon_2)$-Node-DP. Without vertex-set cardinality privatisation, this recovers the bounded variant of Node-DP~\cite{Kearns16}.

Lastly, we clarify how to adapt our Incidence-DP-based graph release framework to notions beyond Incidence-DP. Alg.~\ref{alg:incidence-dp-graph-release} provides the procedure for unparameterised Incidence-DP; further machinery is required to satisfy end-to-end privacy~\cite{Hay16}. The following modifications are required between Lines 1--2 in Alg.~\ref{alg:incidence-dp-graph-release}. Since Edge-DP requires privatisation over the edge-set cardinality (and these are explicitly encoded by Line 1), a private estimation of the input edge-set cardinality $\widetilde{|E|}$ is required in sequential composition with the remainder of the framework, unless $\widetilde{|E|}$ is already recoverable from $A_\epsilon(G)$. Then, insert $W \gets [\widetilde{|E|}]$ before Line 2. 

This is also required for Node-DP, and note that Node-DP incurs a higher sensitivity of $|V|-1$ for edge-set cardinality estimation. Similar privatisation over the vertex-set cardinality $\widetilde{|V|}$ is also required in sequential composition unless $\widetilde{|V|}$ is already recoverable from $A_\epsilon(G)$. Then, additionally insert $V \gets [\widetilde{|V|}]$ before Line 2. 

With the above changes, each additional estimation requires a privacy budget split according to sequential composition, i.e., such that it sums to the total budget. Whether cardinality estimates are derivable from $A_\epsilon(G)$ depends on the query $A$ is based on.

To summarise, an incidence is the atomic vertex-relationship interaction. By controlling which structurally constrained groups of incidences define neighbouring datasets, we can express different graph privacy semantics, as illustrated in Fig.~\ref{fig:idp-group-privacy}. Incidence-DP formalises this through a framework that unifies existing graph privacy notions and enables the design of new ones, such as VPP.

\subsection{Vertex Participation Privacy}\label{incidence-dp.vpp}
We now return to the threat model of Sec.~\ref{preliminaries.threat-model} and formally define the privacy notion motivating this work. 

\begin{definition}[Vertex Participation Neighbours] 
    $G$ and $G'$ are \textit{vertex participation neighbours} if one can be obtained from the other by adding or removing a single vertex and its vertex-local incidences, while all other incidences remain unchanged. Using the representation from Sec.~\ref{incidence-dp.group-parameterisation}, $G$ and $G'$ are neighbouring if and only if $R(G) = (\text{Inc}(G') \setminus \{(v, e) \mid e \in E', v \in \psi(e) \}, |V'|-1)$ for some $v \in V'$, or $R(G') = (\text{Inc}(G) \setminus \{(v, e) \mid e \in E, v \in \psi(e) \}, |V|-1)$ for some $v \in V$.
\end{definition}

\begin{figure}
    \centering
    \begin{tikzpicture}
      \def\nodesize{4.5pt}
      \def\hubsize{5}
      \def\xsep{3}
      \def\ysep{2.8}
    \begin{scope}[shift={(0,0)}]
      \node[circle, thick, draw, inner sep=\nodesize] (C) at (0,0) {};
      \foreach \i in {1,...,\hubsize} {
        \node[circle, thick, draw, inner sep=\nodesize] (N\i)
          at ({360/\hubsize*(\i-1)}:0.75cm) {};
        \draw[thick] (C) -- (N\i);
      }
      \draw[thick] (N2) -- (N1);
      \draw[thick] (N2) -- (N3);
      \draw[thick] (N2) to[bend left=15] (N5);
      \draw[thick] (N4) -- (N5);

    \end{scope}

    \begin{scope}[shift={(\xsep,0)}]
      \node[circle, thick, draw=white, inner sep=\nodesize*1.6] (C) at (0,0) {};
      \def\hubsize{5}
      \foreach \i in {1,...,\hubsize} {
        \node[circle, thick, draw, inner sep=\nodesize] (N\i) 
          at ({360/\hubsize*(\i-1)}:0.75cm) {};   
        \draw[thick] (C) -- (N\i);
      }
      \draw[thick] (N2) -- (N1);
      \draw[thick] (N2) -- (N3);
      \draw[thick] (N2) to[bend left=5] (N5);
      \draw[thick] (N4) -- (N5);

    \end{scope}
    \end{tikzpicture}

    \caption{Example of Vertex Participation Neighbours.}
    \label{fig:vertex-participation-neighbours}
\end{figure}
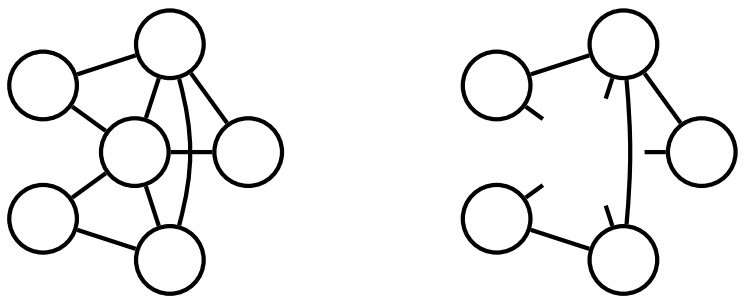

\begin{definition}[Vertex Participation (Differential) Privacy (VPP)] 
    A randomised algorithm $A: \mathcal{H} \rightarrow \mathcal{Y}$ satisfies $\epsilon$-\textit{Vertex Participation Privacy} if for all vertex participation neighbours $G, G' \in \mathcal{H}$ and all possible outputs $Y \subseteq \mathcal{Y}$, Eq.~\ref{eq:graph-dp} holds.
\end{definition}

An example of Vertex Participation Neighbours is shown in Fig.~\ref{fig:vertex-participation-neighbours}, based on the same fixed graph as in Fig.~\ref{fig:neighbouring-graphs}. In contrast to Edge-DP, Node-DP, and Incidence-DP -- which protect individual edges, nodes with all their incident edges, and individual incidences, respectively -- VPP protects vertices and all their \textit{immediate} incidences. Intuitively, VPP protects the association of a vertex to all its edges without necessarily requiring the edges to be fully protected, a distinction not captured by the prior notions.

We use our Incidence-DP framework to achieve VPP, which protects vertex-local incidence groups. Under this notion, a vertex $v$ of degree $d_v$ induces exactly $d_v$ such incidences. Assume $\Delta$. It follows that Incidence-DP instantiated with group size $k=\Delta$, where groups are restricted to be vertex-local, together with a private release of $|V|$ under the neighbouring relation $|V| \sim |V| \pm 1$, is equivalent to the VPP neighbouring relation. Thus, sequentially composing an $\epsilon_1$-DP private vertex count with an $\epsilon_2$-DP Incidence-DP mechanism instantiated in this manner yields $(\epsilon_1 + \Delta\epsilon_2)$-VPP.

To use VPP within our Incidence-DP-based graph release framework, similar adaptations are required; privatisation over the vertex-set cardinality $\widetilde{|V|}$ is required to satisfy end-to-end privacy. This must be computed in sequential composition with the remainder of the framework unless $\widetilde{|V|}$ is already recoverable from $A_\epsilon(G)$. Then, insert $V \gets [\widetilde{|V|}]$ before Line 2 in Alg.~\ref{alg:incidence-dp-graph-release}.

We note two important distinctions from both Edge-DP with group privacy and standard Node-DP, which illustrate the additional flexibility provided by Incidence-DP. A natural attempt to realise VPP using Edge-DP is to invoke group privacy with $k=\Delta$. However, Edge-DP protects groups of complete edge records, whereas VPP protects the incidences induced by a single vertex. Since an edge necessarily includes information about two vertices, Edge-DP cannot selectively protect the incidence pattern of one vertex while leaving the remaining incidence structure unchanged. Thus, group privacy applied to Edge-DP does not recover VPP. 

VPP also provides a distinct privacy guarantee from standard Node-DP. Node-DP protects a vertex together with all incident edges and therefore treats changes to both vertex participation and edge structure as sensitive. By contrast, VPP protects only a vertex's participation as expressed through its own incidence pattern. Edges are not implicitly treated as private records merely because they are incident to a protected vertex. This relaxed privacy model can preserve more structural information than Node-DP and may be appropriate when the primary concern is concealing vertex participation while retaining edge-level utility. The suitability of this trade-off ultimately depends on the application domain.

\section{Applications and Evaluations}\label{applications-and-evaluations}

VPP targets settings where a relationship record (edge) is not itself sensitive, but its association with a participant is. This contrasts with other vertex-level privacy notions such as Node-DP, which additionally protects all incident relationships upon a vertex. VPP should therefore be viewed as complementary to Node-DP, rather than a replacement. When incident relationships are also sensitive, Node-DP remains appropriate; when participation is the primary concern, VPP provides a better-aligned privacy target while avoiding further perturbation imposed by Node-DP.

Queries classed as directly feasible and advantageous in Secs.~\ref{incidence-dp.mechanism-design.what-queries-are-feasible}--\ref{incidence-dp.mechanism-design.what-queries-are-advantageous} primarily capture lower-order structure. An illustrative concept is the $d$K-series~\cite{Mahadevan06}, a framework characterising degree correlations, where larger $d$ captures increasingly higher-order structure (e.g., 0K: average degree; 1K: degree distribution; 2K: joint degree distribution; 3K: connectivity of triples of vertices). Since many queries identified in our framework are closely related to the 0K--2K levels of the $d$K-series, applications whose utility largely derives from lower-order structural patterns should benefit most from VPP. This also includes applications where the desired utility measures strongly correlate with lower-order patterns. Furthermore, as discussed in Sec.~\ref{incidence-dp.group-parameterisation}, sensitivity depends on the best available upper bound for the maximum degree; therefore, applications where such bounds can be reasonably assumed are particularly suitable.

Examples of potentially suitable domains include proximity and telecommunication networks, where structural patterns are of interest while individual participation remains sensitive; social and information networks, where the interaction structure may be analysed but membership in a community is itself sensitive; organisational communication networks, where communication structure is valuable while employee participation requires protection; and public transaction or blockchain networks, where transaction structure may be observable while participant identity remains sensitive.

Several metrics of interest were identified in Sec.~\ref{incidence-dp.mechanism-design}. We exclude discussions of edge and vertex counts due to their triviality, as well as functions of the vertex cover, since exact computation is impractical for typical real-world instances. We focus on degree distribution, joint degree distribution, and assortativity, analysing them theoretically before evaluating a release mechanism based on our incidence-based framework. 
For these queries, sensitivity analysis is often sufficient to understand expected utility, as sensitivity determines the noise required by many standard DP mechanisms. Many state-of-the-art Node-DP methods seek to reduce effective sensitivity through bounded-degree projection and related preprocessing techniques~\cite{Kasiviswanathan13a, Blocki13, Day16, Raskhodnikova16, Ding18}. We can also employ these techniques within our framework. Thus, the primary distinction lies in the neighbouring relation and the resulting sensitivity analysis, which we examine in Sec.~\ref{applications-and-evaluations.queries}. For completeness, we also compare the sensitivities under Edge-DP and Node-DP. Intuitively, Incidence-DP relates to Edge-DP the same way that VPP relates to Node-DP -- both replace a coarser structural unit with one of its constituent components.

Following the query-specific analyses, we evaluate release mechanisms (Sec.~\ref{applications-and-evaluations.releases}). This lets us examine not only the queries for which our framework provides direct advantages but also how downstream post-processing affects the utility of measures that are otherwise not directly feasible or advantageous.

\paragraph{Motivating Example}
Consider the communication graph induced by an organisation's internal messaging platform, where vertices represent individuals and edges represent communication-event records (e.g., messages) that are retained and represented as relationships between participants. Real-world examples of such organisational messaging platforms include Slack and Mattermost. %
Analyses of these graphs reveal communication dynamics, collaboration patterns, and organisational structure, but privacy concerns may include user re-identification, disclosure of sensitive internal activity, or exposure of confidential communication behaviour. 

Under Edge-DP, individual communication relationships are protected, limiting how far an adversary can infer the presence or absence of a particular communication. Under Node-DP, both an individual's participation and all communications incident to that individual are protected. %

VPP extends this idea to an individual's participation pattern as a whole, since an adversary should not be able to substantially determine whether a person participates in the communication network, even if the communications themselves are not necessarily private. Here, communication-event records may be retained independently of the participant associations they contain. Excluding an individual under VPP removes that vertex and its endpoint associations, while the communication record itself and the other participant's association remain. The retained incidence therefore represents the counterparty's recorded communication activity decoupled from the excluded individual's identity, rather than a reference to a known participant. In this sense, VPP protects whether the released structural dataset includes the individual, without requiring the historical communication event itself to be removed. For example, this may be appropriate for communication archives and organisational messaging platforms, where communication records may persist while participation in the released network remains sensitive.

\subsection{Query-Specific Analyses}\label{applications-and-evaluations.queries}
For all the following queries $f$, we write $\delta f := f(G') - f(G)$ for adjacent $G, G'$. Hence, the sensitivity is given as $|\delta f|$. We also write the assumed maximum degree as $\Delta$.

\subsubsection{Degree Distribution}
The degree distribution of a graph is a histogram $P: \mathcal{G} \to \mathbb{N}^{\Delta+1}$, where each $P(G)_i$ expresses the number of vertices in a graph $G \in \mathcal{G}$ with degree $i$ for $i \in \llbracket 0, \Delta \rrbracket$. Extending our motivating scenario, the degree distribution describes how many organisation members have a given number of communication partners. Without privacy protections, this can facilitate participation inference. For example, if an adversary knows that a particular executive communicates with almost everyone in the organisation, observing a corresponding extreme degree value may provide evidence that the executive is represented in the dataset.

For a well-studied query in graph privacy~\cite{Li23}, tight sensitivity bounds have been established under both Edge- and Node-DP regimes. Under Edge-DP, Wang and Wu~\cite{Wang13} showed that the sensitivity of the degree distribution is $4$. Under Node-DP, Day et al.~\cite{Day16} showed that the sensitivity of the degree distribution is $2\Delta - 1$.

\begin{theorem}[Degree Distribution Sensitivity under Incidence-DP with Bounded Degree]\label{th:dd-idp}
Let $G' = G \setminus \{(v, e)\}$ where $v \in \psi(e)$. Then, $|\delta P| = 2$.
\hfill\hyperref[proof:dd-idp]{Proof in App. A.}
\end{theorem}

\begin{theorem}[Degree Distribution Sensitivity under Vertex Participation Privacy with Bounded Degree]\label{th:dd-vmdp}
Let $G, G'$ be neighbours under VPP, and $\Delta$ be the maximum degree. Then, $|\delta P| = 1$.
\hfill\hyperref[proof:dd-vmdp]{Proof in App. A.}
\end{theorem}

Fig.~\ref{fig:dd-jdd-query}(a) shows a sensitivity and noise-calibration experiment, comparing the mean absolute error produced by noise calibrated to each of the four sensitivities. The experiment does not require a specific graph: we fix $\Delta=1000$, use the Geometric mechanism~\cite{Ghosh09} truncated to the range $[0, \Delta]$, and average the observed errors over $1000$ trials for each degree value in $[1, 2, \ldots, 10, 20, \ldots, 100, 200, \ldots 1000]$. Since the degree distribution is \textit{incidence-decomposable}, Incidence-DP and VPP have smaller sensitivities, corresponding to smaller observed errors, higher accuracy, and greater utility. Changing $\Delta$ shifts the curves according to the sensitivity bounds.

\subsubsection{Joint Degree Distribution}
The joint degree distribution of a graph is a histogram $Q: \mathcal{G} \to \mathbb{N}^{(\Delta+1) \times (\Delta+1)}$, where each $Q(G)_{i,j}$ expresses the number of edges in a graph $G \in \mathcal{G}$ that connect a vertex of degree $i$ to a vertex of degree $j$ for $i, j \in \llbracket 0, \Delta \rrbracket$. Following the motivating scenario, the joint degree distribution describes how members with different numbers of communication partners interact. Releasing this information without privacy protections can strengthen inferences about participants. For example, if an adversary knows that a member has few contacts, the joint degree distribution may reveal the types of members with whom they are likely to communicate, providing information about their role or participation within the organisation. It may also reveal broader degree-correlation patterns, such as assortativity.

Under Edge-DP, Wang and Wu~\cite{Wang13} showed that the sensitivity of the joint degree distribution is $4\Delta - 3$. This differs from the value reported in~\cite{Sala11}, which presents a smaller constant term, yielding a strictly lower expression and not upper-bounding the worst-case sensitivity. Under Node-DP, Iftikhar and Wang~\cite{Iftikhar21} showed the sensitivity for the joint degree distribution to be $2\Delta^2 + \Delta$. We derive a minor tightening to $2\Delta^2 - \Delta$, with details in Prop.~\ref{prop:jdd-ndp}, App.~\ref{appendix.proofs}.

\begin{theorem}[Joint Degree Distribution Sensitivity under Incidence-DP with Bounded Degree]\label{th:jdd-idp}
Let $G' = G \setminus \{(v, e)\}$ where $v \in \psi(e)$. Then, $|\delta Q| \le 2\Delta-1$.
\hfill\hyperref[proof:jdd-idp]{Proof in App. A.}
\end{theorem}

\begin{theorem}[Joint Degree Distribution Sensitivity under Vertex Participation Privacy with Bounded Degree]\label{th:jdd-vmdp}
Let $G, G'$ be neighbouring under VPP, and let $\Delta$ be the maximum degree. Then, $|\delta Q| \le \Delta$.
\hfill\hyperref[proof:jdd-vmdp]{Proof in App. A.}
\end{theorem}

\begin{figure}
    \centering
    \includegraphics[width=0.8\columnwidth]{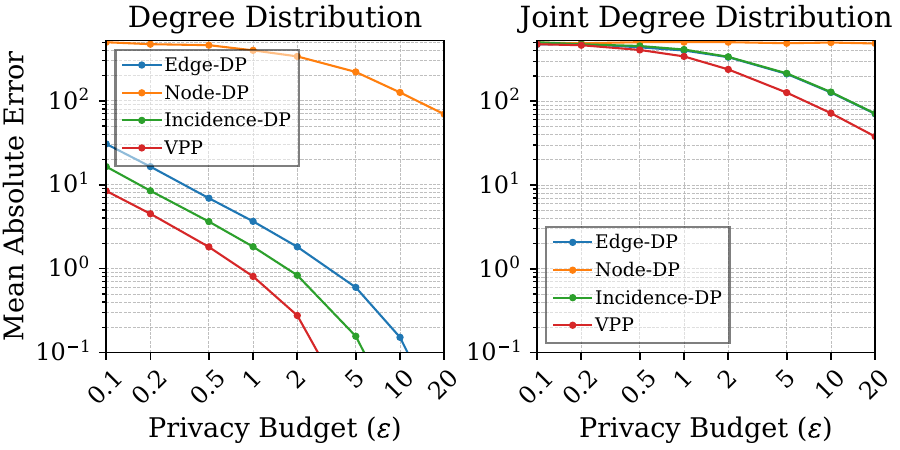}
    \vspace{-3mm}
    \caption{Mean absolute error (MAE) in: (a) degree distribution; and (b) joint degree distribution, for various DP notions.}
    \label{fig:dd-jdd-query}
    \vspace{-1mm}
\end{figure}

Fig.~\ref{fig:dd-jdd-query}(b) shows the same noise-calibration experiment as Fig.~\ref{fig:dd-jdd-query}(a) with all the same parameters on the joint degree distribution. As with the degree distribution, the derived sensitivities suggest, and we observe, lower errors for Incidence-DP and VPP. However, since the joint degree distribution is a \textit{mixed} query, the advantage is less pronounced than for the degree distribution.

\subsubsection{Assortativity}
The assortativity~\cite{Newman02} of a graph is a coefficient $r: \mathcal{G} \to [-1, 1]$ that measures the correlation of nodes attaching to others of a similar degree. %
It is defined as:
\begin{equation*}
    r(G) = \frac
        {|E|^{-1} \sum_{(u, v) \in E}d_u d_v - (|E|^{-1}\sum_{(u, v) \in E}\frac{1}{2}(d_u + d_v))^2}
        {|E|^{-1}\sum_{(u, v) \in E}\frac{1}{2}(d_u^2 + d_v^2) - (|E|^{-1}\sum_{(u, v) \in E}\frac{1}{2}(d_u + d_v))^2}
\end{equation*}
In the running scenario, assortativity quantifies how much similarly connected members communicate. This can reveal structural properties that aid participation inference; for example, high assortativity indicates communication among similarly connected members, while disassortativity indicates the opposite. Such information can narrow the set of plausible communication patterns associated with a target individual.

To our best knowledge, theoretical bounds on sensitivity for assortativity have not been established for the centralised DP setting. Thus, we establish them here, although we note that these are not tight; we leave this for future work. Previously, they have appeared only for the localised setting in non-peer-reviewed literature~\cite{Ma25}. Since the metric relies on measuring the degree variance, regular graphs return an undefined result ($0/0$, often interpreted as $0$ to indicate neither assortative nor disassortative mixing). To address this, we introduce a second parameter, $\sigma'^2$, which we assume publicly and represents the lower bound on per-incidence degree variance.

\begin{theorem}[Assortativity Sensitivity under Edge-DP with Bounded Degree and Variance]\label{th:ass-edp}
    Let $G' = G \setminus \{e^*\}$ for some edge $e^* = (u, v)$, and write $\sigma'^2 = \text{Var}_{e \sim G'}(d_e)$. Then:
    \begin{equation*}
        |\delta r| \le \frac{(16|E| + 8)\Delta^2}{(|E|-1)^2\sigma'^2}.
    \end{equation*}
\hfill\hyperref[proof:ass-edp]{Proof in App. A.}
\end{theorem}

\begin{theorem}[Assortativity Sensitivity under Node-DP with Bounded Degree and Variance]\label{th:ass-ndp}
    Let $G' = G \setminus \{v\}$ for some vertex $v$ of degree $k = d_v$.
    Remove the $k$ edges incident to $v$ in any order to form a chain $G = G_0 \sim \ldots \sim G_k = G'$, where consecutive graphs differ in exactly one edge (so that each step is an Edge-DP neighbouring pair).
    Assume $|E| > \Delta$, and let $\sigma'^2$ lower-bound $\text{Var}_{e \sim G_i}(d_e)$ for all $1 \le i \le k$. Then,  
    \begin{equation*}
        |\delta r| \le \frac{(16|E|+8)\Delta^3}{(|E|-\Delta)^2\sigma'^2}.
    \end{equation*}
\hfill\hyperref[proof:ass-ndp]{Proof in App. A.}
\end{theorem}

With incidences, local degrees include half-edges, while connectivity remains dependent on $E_F$; thus, for the remainder of this section, we denote $d_x:= d_x^T$ to consider local vertex degrees and $E:=E_F$ to maintain connectivity.%

\begin{theorem}[Assortativity Sensitivity under Incidence-DP with Bounded Degree and Variance]\label{th:ass-idp}
    Let $G' = G \setminus \{(v, e)\}$ where $v \in \psi(e)$, assume $|E| > 1$, and write $\sigma'^2 = \text{Var}_{e \sim G'}(d_e)$. Then:
    \begin{equation*}
        |\delta r| \le \frac{(24|E| + 9)\Delta^2}{2(|E| - 1)^2 \sigma'^2}.
    \end{equation*}
\hfill\hyperref[proof:ass-idp]{Proof in App. A.}
\end{theorem}

\begin{theorem}[Assortativity Sensitivity under Vertex Participation Privacy with Bounded Degree and Variance]\label{th:ass-vmdp}
    Let $G$ and $G'$ be neighbouring under VPP. They differ in $k \le \Delta$ incidences, all incident to the same vertex $v$. Order these incidences arbitrarily to form a chain $G = G_0 \sim \ldots \sim G_k = G'$, where consecutive graphs differ in exactly one incidence at $v$ (so that each step is an Incidence-DP neighbouring pair). 
    Assume $|E| > \Delta$ and let $\sigma'^2$ lower bound $\text{Var}_{e \sim G_i}(d_e)$ for all $1 \le i \le k$. Then, 
    \begin{equation*}
        |\delta r| \le \frac{(24|E| + 9)\Delta^3}{2(|E|-\Delta)^2\sigma'^2}.
    \end{equation*}
\hfill\hyperref[proof:ass-vmdp]{Proof in App. A.}
\end{theorem}

The sensitivity bounds for Edge- and Incidence-DP follow the same proof techniques as those for Node-DP and VPP, making comparisons between these pairings direct and methodologically consistent. The fundamental comparison is at the per-step level between Theorems~\ref{th:ass-edp} and~\ref{th:ass-idp}. The ratio is $\frac{32|E|+16}{24|E|+9}$, which exceeds $\frac{4}{3}$ for all 
$|E| \ge 1$. 
Since Theorems~\ref{th:ass-ndp} and~\ref{th:ass-vmdp} are obtained by applying group privacy to Theorems~\ref{th:ass-edp} and~\ref{th:ass-idp} respectively, the same ratio propagates to the $(k \le \Delta)$-step comparison. Thus, for any fixed privacy budget $\epsilon$, a DP assortativity mechanism calibrated to the Incidence-DP or VPP bound adds strictly less noise (by a factor $\ge \frac{4}{3}$) than its counterpart calibrated to the corresponding Edge- or Node-DP bound, respectively. We note that this compares upper bounds; a formal sensitivity separation would also require lower bounds, %
which we leave as future work. 

\begin{figure}
    \centering
    \includegraphics[width=\columnwidth, trim=0.5cm 0.6cm 0.5cm 2.75cm, clip]{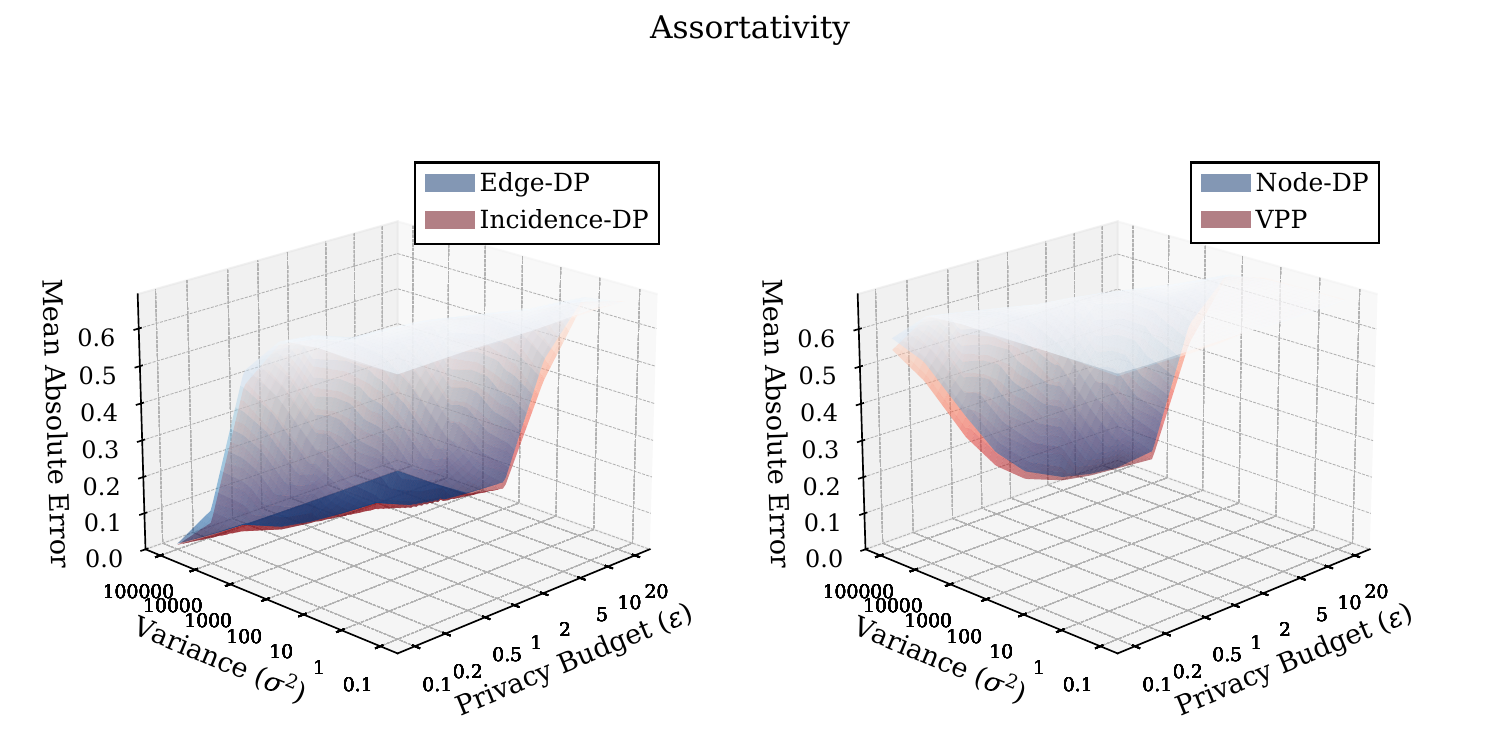}
    \vspace{-6mm}
    \caption{MAE in assortativity over various DP notions.}
    \label{fig:asst-query}
    \vspace{-1mm}
\end{figure}

Fig.~\ref{fig:asst-query} shows the same noise-calibration experiment, comparing errors from noise incurred by assortativity sensitivities, with a fixed edge-set size $|E| = 1000$ and maximum degree $\Delta = 100$. Errors were averaged over 1000 trials per assortativity value in $[-1, -0.95, -0.90, \ldots, 0.90, 0.95, 1]$. The additional dimension indicates that errors tend to be lower when variance is large. Although Incidence-DP yields a tighter sensitivity bound for assortativity, the resulting utility improvement is modest in practice. This is because assortativity is a \textit{mixed} query, for which the theoretical advantage ratio is more restricted, and because additional signal distortion may arise from the bounded output range of $[-1,1]$ enforced through the Bounded Laplace mechanism~\cite{Holohan19}. Thus, while Incidence-DP provides a theoretical advantage for assortativity, exploiting it in practice remains challenging and warrants further investigation.

\subsection{Evaluation of Release Mechanisms}\label{applications-and-evaluations.releases}

We empirically evaluate release mechanisms according to the framework presented in Sec.~\ref{incidence-dp.mechanism-design.release-mechanisms}. The purpose of the evaluation is to investigate the real-world utility arising from release mechanisms based on utility metrics that were identified as directly feasible and advantageous in Sec.~\ref{incidence-dp.mechanism-design}, and to assess the extent to which these positively influence others that must be applied as a post-processed query on the private release for the chosen applications.

The evaluation presented in this section compares a VPP release mechanism instantiated with our Incidence-based graph release framework (Alg.\ref{alg:incidence-dp-graph-release}) against a selection of established Node-DP graph release baseline mechanisms detailed below. The evaluation measures the utility of each of these vertex-level privacy mechanisms. 

An additional evaluation comparing utility across each of the DP notions explored in this work is provided in App.~\ref{secondary-evaluation}. This isolates the effect of the neighbouring relation under the same algorithmic given by our graph release framework. Its results support VPP as a viable alternative to Node-DP in vertex-centric graph privacy.

Furthermore, we designed another VPP mechanism based on the joint degree distribution metric. Due to its computational hardness, evaluation was only feasible on small graphs, thus we include a preliminary evaluation comparing this mechanism, the degree distribution-based VPP mechanism, and the other Node-DP baselines on a singular small dataset in App.~\ref{jdd-mechanism}. Its results indicate a trade-off between computational efficiency and accuracy, as the joint degree distribution-based VPP mechanism yields more accurate results over most metrics.

\vspace{-0.75mm}

\subsubsection{Implementation of a Release Mechanism based on the Degree Distribution}\label{implementation-details}
We use our framework (Alg.~\ref{alg:incidence-dp-graph-release}, with cardinality privatisations added as described in Sec.~\ref{incidence-dp.vpp}) to implement a VPP mechanism based on the degree distribution.
For a given privacy budget $\epsilon$, we first obtain $\widetilde{|V|}$ by privately estimating the vertex count with the Laplace mechanism~\cite{Dwork06} and privacy budget $0.1\epsilon$. The remaining $0.9\epsilon$ is used in sequential composition for the remainder of the mechanism.
In a privatised degree distribution histogram $p$, denote the estimated entry for degree $i$ as $p_i$. To ensure $p$ is graphic, we run the following mixed-integer linear program (MILP) and use rejection sampling to enforce the Erd\H{o}s-Gallai theorem~\cite{Erdos60}, yielding $\hat{p}$. In line with our framework, we perform approximate constrained random sampling of bipartite edges, using $\hat{p}$ for one partition, and $d_w = 2$ for each vertex $w$ in the other. We obtain the final graph by applying the edge-merging algorithm $S_{\mathcal{G}}^{-1}$. One could instead directly generate a graph by invoking the Havel-Hakimi algorithm~\cite{Hakimi62} on $\hat{p}$; however, this is known to strongly bias the output toward high assortativity, and whether this is acceptable or desirable depends on the context. Our constrained random sampling approach does not favour same-degree pairings.
{\small
\begin{align*}
\text{minimise} \quad   & \sum d_i \\
\text{subject to} \quad & |g_i - p_i| \le d_i \\
                        & \sum g_i = \widetilde{|V|} \\
                        & \sum g_i i = 2|E| \\
                        & g_i \in \mathbb{N}, \quad \forall i \in  \llbracket 0, \Delta \rrbracket \\
                        & d_i \in \mathbb{R}_{\ge 0} \quad \forall i \in \llbracket 0, \Delta \rrbracket.
\end{align*}
} 
This program is part of the \textit{project} stage of our framework. As mentioned in Sec.~\ref{incidence-dp.mechanism-design.release-mechanisms}, this optimisation step is the main computational bottleneck. Although we instantiate our framework with a global optimisation algorithm here, one could trade solution accuracy for computational efficiency by using a polynomial-time algorithm to obtain an approximate solution. Our implementation solves the MILP with a $1\%$ optimality gap, and successful graph-generation runs completed in $<5$ seconds, excluding restarted attempts.

\subsubsection{Methodology and Setup}
We evaluate our mechanisms across six privacy budgets: $\epsilon \in [0.5, 1, 2, 5, 10, 20]$. These values approximately follow an exponential growth pattern, reflecting the relationship of $\epsilon$ in the DP formulation, maintaining consistency between noise and utility levels and clarifying observable trends; we also rounded values to maintain comparability with existing studies. We cover a wide range of $\epsilon$ to reflect ``strong'', ``moderate'', and ``weak'' privacy levels, enabling us to observe the full privacy–utility trend. %
For each evaluation, we run 10 trials and take the average.

\vspace{-0.9mm}

\paragraph{Baselines} 
We adopt the following state-of-the-art baselines to evaluate our VPP mechanism: $\pi_v$~\cite{Jian23}, $\pi_e$~\cite{Jian23}, and PrivDPR~\cite{Zhang25}. These mechanisms synthesise graphs under Node-DP. We consider Node-DP the most appropriate comparison as both Node-DP and VPP target vertex-level privacy, differing primarily in whether they treat incident edge structure as part of the protected unit. Thus, these baselines allow us to evaluate the utility gained by decoupling vertex participation from automatic incident-edge protection. We also considered PrivCom~\cite{Zhang23}; however, we could not obtain an implementation or reproduce the reported results. %
Finally, we evaluate only completed, peer-reviewed works and exclude relevant mechanisms beyond this scope.

Unlike our VPP mechanism, which provides pure DP, the baselines provide approximate DP guarantees~\cite{Dwork06}. We set $\delta=10^{-5}$ for all baselines, following the methodologies of their original respective studies. For our evaluation, pure DP provides the stronger guarantee for the same neighbouring relation; however, neighbouring relations differ, as VPP intentionally protects less than Node-DP. Thus, our evaluation compares utility at a matched nominal $\epsilon$, with the aforementioned difference in guarantees.

PrivDPR uses a bounded Node-DP neighbouring relation in which vertex-set cardinality is treated as public~\cite{Kearns16}. It also has substantial scalability requirements as it must store a full adjacency matrix during optimisation, preventing evaluation on Epinions in our setting. PrivDPR nevertheless reports strong utility and is therefore an informative comparison. An independent DP audit of the mechanism identified issues with the authors' released source code, with results indicating a violation of PrivDPR's claimed universal DP guarantee, at the $99\%$ confidence level~\cite{DSilva26Audit}. Accordingly, its utility results should be interpreted with caution.

\vspace{-0.9mm}

\paragraph{Datasets}
In line with the application domains identified above, we source four datasets from the SNAP~\cite{snap}, KONECT~\cite{Konect}, and Network Data~\cite{nr} repositories. Gnutella25~\cite{Gnutella25} represents an internet peer-to-peer network; Digg~\cite{Digg} represents a reply (communication) network on a social news website; a BFS-sampled subgraph of Rabobank~\cite{Rabobank} represents a transaction network; and Epinions~\cite{Epinions} represents the trust network between online social network users.

We applied the following preprocessing. Since our work focuses on undirected graphs, we converted any originally directed graphs to undirected, %
enforced an upper bound on the maximum degree and discarded outlier vertices with exceeding degrees. To maintain connectivity, we retained the largest connected component. The properties of the datasets after preprocessing are shown in Table~\ref{tab:datasets}. We intentionally selected the datasets to vary in size and domain. Note that density varies less than typically across the datasets due to our maximum degree bound, and since the preprocessing is data-dependent, the DP guarantees apply to the preprocessed graphs.

\begin{table}
    \centering \small
    \setlength{\tabcolsep}{3pt}
    \begin{tabular}{|r|c|c|c|c|}
        \hline & \textbf{Gnutella25} & \textbf{Digg} & \textbf{Rabobank} & \textbf{Epinions} \\
        \hline $|V|$                      & 22615 & 29572 & 50037  & 98252 \\
        \hline $|E|$                      & 54451 & 84807 & 155340 & 543026 \\
        \hline $\Delta$                   &    50 &   250 &  1000 &  1000 \\
        \hline Density {($\times 10^{-4}$)}  & 2.129 & 1.940 & 1.241 & 1.125 \\
        \hline Harmonic Diameter                 & 5.369 & 4.518 & 3.855 & 4.242 \\
        \hline 
    \end{tabular}
    \caption{Dataset properties after preprocessing.}
    \label{tab:datasets}
    \vspace{-5mm}
\end{table}

\paragraph{Metrics}
Our evaluation assesses the similarity between input and output graphs produced by the DP mechanisms.
Since similarity can be defined in different ways, we use multiple measures that quantify error over a selection of micro- and macroscopic graph metrics. We provide their formal definitions in App.~\ref{appendix.metrics-definitions}. 
For local (i.e., node-level) statistics, we measure distributional errors for vertex degrees, betweenness centralities, clustering coefficients, and $k$-core numbers, which reflect the preservation of local connectivity, information flow, cohesion, and structural robustness (to iterative removal of low-degree nodes, reflecting the cohesion of tightly connected core layers). Aligning with earlier studies~\cite{DSilva26}, we use the Wasserstein distance~\cite{Villani09} to quantify distributional errors. 
For global measures, we report absolute errors in the number of vertices and edges, and density, capturing sparsity, and the relative error in harmonic diameter to evaluate reachability patterns.

\subsubsection{Results and Discussion}\label{applications-and-evaluations.releases.results-and-discussion}
\begin{table*}[!ht]
    \footnotesize
    \centering
    \setlength{\tabcolsep}{2.4pt}
    \begin{tabular}{ccc|r||cccc||cccc||cccc||ccc|}
        \multicolumn{4}{c}{} & \multicolumn{4}{c}{\textbf{Gnutella25}} & \multicolumn{4}{c}{\textbf{Digg}}  & \multicolumn{4}{c}{\textbf{Rabobank}}  & \multicolumn{3}{c}{\textbf{Epinions}} \\

        \cline{4-19} \multirow{7}{*}{\textbf{(a)}} & 
        \multirow{7}{*}{\rotatebox[origin=c]{90}{\textbf{$\boldsymbol{|V|}$ Err}}} & 
        \multirow{7}{*}{\rotatebox[origin=c]{90}{Privacy Budget}} & $\boldsymbol{\epsilon}$ &
        $\boldsymbol{\pi_v}$ & $\boldsymbol{\pi_e}$ & \scriptsize{{\color{black!90} \textit{PrivDPR*}}} & \textbf{VPP} &
        $\boldsymbol{\pi_v}$ & $\boldsymbol{\pi_e}$ & \scriptsize{{\color{black!90} \textit{PrivDPR*}}} & \textbf{VPP} &
        $\boldsymbol{\pi_v}$ & $\boldsymbol{\pi_e}$ & \scriptsize{{\color{black!90} \textit{PrivDPR*}}} & \textbf{VPP} &
        $\boldsymbol{\pi_v}$ & $\boldsymbol{\pi_e}$ & \textbf{VPP} \\
        \noalign{\vskip0.25pt}\cline{4-19}\noalign{\vskip-1pt}\cline{4-19}\noalign{\vskip0.75pt}  & & & 0.5 & 
                22539.8 & 45.4000  & 0.00000       & 15.8000   &
                29394.3 & 48.1000  & 0.00000       & 19.9000   &
                49886.0 & 45.1000  & 0.00000       & 25.7000   &
                98158.2 & 43.1000  & 12.9000 \\
        \cline{4-19}  & & & 1 & 
                22539.8 & 22.5000  & 0.00000       & 7.60000   &
                29394.3 & 23.8000  & 0.00000       & 11.8000   &
                49886.0 & 22.3000  & 0.00000       & 9.50000   &
                98158.2 & 21.3000  & 10.6000 \\
        \cline{4-19}  & & & 2 & 
                22539.8 & 11.0000  & 0.00000       & 6.20000    &
                29394.3 & 11.6000  & 0.00000       & 6.30000    &
                49886.0 & 10.9000  & 0.00000       & 5.90000    &
                98158.2 & 10.3000  & 5.90000    \\
        \cline{4-19}  & & & 5 & 
                22539.8 & 4.00000   & 0.00000       & 2.20000    &
                29394.3 & 4.20000   & 0.00000       & 1.00000    &
                49886.0 & 4.00000   & 0.00000       & 2.50000    &
                98158.2 & 3.90000   & 3.00000    \\
        \cline{4-19}  & & & 10 & 
                22539.8 & 1.90000   & 0.00000      & 1.00000    &
                29394.3 & 1.90000   & 0.00000      & 1.30000    &
                49886.0 & 1.90000   & 0.00000      & 0.10000    &
                98158.2 & 1.80000   & 0.50000    \\
        \cline{4-19}  & & & 20 & 
                22539.8 & 0.90000   & 0.00000       & 0.30000    &
                29394.3 & 0.80000   & 0.00000       & 0.00000    &
                49886.0 & 0.90000   & 0.00000       & 0.40000    &
                98158.2 & 0.90000   & 0.30000    \\
        \cline{4-19} \\ [-6pt]
 
        \cline{4-19} 
        \multirow{6}{*}{\textbf{(b)}} & 
        \multirow{6}{*}{\rotatebox[origin=c]{90}{\textbf{$\boldsymbol{|E|}$ Err}}} & 
        \multirow{6}{*}{\rotatebox[origin=c]{90}{Privacy Budget}} & 
         0.5 & 
            52019.4 & 54442.2 & 420800 & 26.3000 &
            71502.7 & 84798.4 & 727926 & 39.0000 &
            139869 & 155331 & 2171584 & 48.6000 &
            538709 & 543016 & 173.100 \\
        \cline{4-19} &   & & 1 &  
            52019.4 & 54441.8 & 420795 & 22.3000 &
            71502.7 & 84797.6 & 727929 & 37.7000 &
            139869 & 155331 & 2171585 & 44.0000 &
            538709 & 543017 & 168.800 \\
        \cline{4-19} &   & & 2 & 
            52019.4 & 54440.0 & 420798 & 24.9000 &
            71502.7 & 84795.7 & 727933 & 36.6000 &
            139869 & 155330 & 2171590 & 45.8000 &
            538709 & 543015 & 173.500 \\
        \cline{4-19} &   & & 5 & 
            52019.4 & 54437.8 & 420798 & 25.4000 &
            71502.7 & 84792.6 & 727926 & 37.3000 &
            139869 & 155327 & 2171600 & 43.9000 &
            538709 & 543011 & 163.200 \\
        \cline{4-19} &   & & 10 &  
            52019.4 & 54435.0 & 420802 & 25.2000 &
            71502.7 & 84789.4 & 727928 & 33.9000 &
            139869 & 155320 & 2171576 & 40.5000 &
            538709 & 543002 & 167.800 \\
        \cline{4-19} &   & & 20 & 
            52019.4 & 54427.7 & 420802 & 24.0000 &
            71502.7 & 84780.1 & 727920 & 36.4000 &
            139869 & 155310 & 2171589 & 42.0000 &
            538709 & 542981 & 168.400 \\
        \cline{4-19} &  \\ [-6pt]

        \cline{4-19} \multirow{6}{*}{\textbf{(c)}} & 
        \multirow{6}{*}{\rotatebox[origin=c]{90}{\textbf{Density Err}}} & 
        \multirow{6}{*}{\rotatebox[origin=c]{90}{Privacy Budget}} & 
        0.5 &
            4271052 & 21290.8 & 16456.3 & 2.80150 &
            4932330 & 1939.42 & 16648.3 & 2.80583 &
            4274910 & 1240.84 & 17347.3 & 1.40830 &
            5057534 & 1125.03 & 0.41690 \\
        \cline{4-19} &  & & 1 & 
            4271052 & 21290.6 & 16456.1 & 1.53713 &
            4932330 & 1939.40 & 16648.4 & 1.13538 &
            4274910 & 1240.84 & 17347.3 & 0.62081 &
            5057534 & 1125.03 & 0.32751 \\
        \cline{4-19} &  & & 2 & 
            4271052 & 21289.9 & 16456.2 & 1.07078 &
            4932330 & 1939.35 & 16648.5 & 1.37432 &
            4274910 & 1240.83 & 17347.4 & 0.49291 &
            5057534 & 1125.03 & 0.28389 \\
        \cline{4-19} &  & & 5 & 
            4271052 & 21289.1 & 16456.2 & 0.99322 &
            4932330 & 1939.28 & 16648.3 & 0.85307 &
            4274910 & 1240.80 & 17347.5 & 0.35563 &
            5057534 & 1125.02 & 0.31064 \\
        \cline{4-19} &  & & 10 & 
            4271052 & 21288.0 & 16456.3 & 1.02312 &
            4932330 & 1939.21 & 16648.4 & 0.86710 &
            4274910 & 1240.75 & 17347.3 & 0.31857 & 
            5057534 & 1125.00 & 0.34994 \\
        \cline{4-19} &  & & 20 & 
            4271052 & 21285.1 & 16456.4 & 0.91974 &
            4932330 & 1939.00 & 16648.2 & 0.83250 &
            4274910 & 1240.67 & 17347.4 & 0.33551 &
            5057534 & 1124.96 & 0.34203 \\
        \cline{4-19} &  \\ [-6pt]

        \cline{4-19} \multirow{6}{*}{\textbf{(d)}} & 
        \multirow{6}{*}{\rotatebox[origin=c]{90}{\textbf{Harm Diam Err}}} & 
        \multirow{6}{*}{\rotatebox[origin=c]{90}{Privacy Budget}} & %
        0.5 &
            $\infty$ & 5421841 & 0.457627 & 0.078292 &
            0.703603 & 14034915 & 0.368156 & 0.225408 &
            $\infty$ & 43747933 & 0.281354 & 0.421244 &
             0.686112 & 126799869 & 0.137798 \\
        \cline{4-19} &  & & 1 & 
            $\infty$ & 5256700 & 0.457624 & 0.079823 &
            0.703603 & 10773558 & 0.368157 & 0.227001 &
            $\infty$ & 39471551 & 0.281355 & 0.430874 &
            0.686112 & 124716845 & 0.139201 \\
        \cline{4-19} &  & & 2 & 
            $\infty$ & 3971594 & 0.457627 & 0.080072 &
            0.703603 & 8210936  & 0.368157 & 0.228172 &
            $\infty$ & 32134120 & 0.281356 & 0.435576 &
            0.686112 & 111609082 & 0.139940 \\
        \cline{4-19} &  & & 5 & 
            $\infty$ & 3514844 & 0.457626 & 0.080276 &
            0.703603 & 7061520  & 0.368156 & 0.228468 &
            $\infty$ & 22472477 & 0.281356 & 0.437764 &
            0.686112 & 78295067  & 0.140325 \\
        \cline{4-19} &  & & 10 & 
            $\infty$ & 2359791 & 0.457630 & 0.080252 &
            0.703603 & 5241603  & 0.368158 & 0.228540 &
            $\infty$ & 13866751 & 0.281354 & 0.437982 &
            0.686112 & 42466933  & 0.140346 \\
        \cline{4-19} &  & & 20 & 
            $\infty$ & 1581627 & 0.457635 & 0.080288 &
            0.703603 & 3359863  & 0.368156 & 0.228471 &
            $\infty$ & 8513856  & 0.281356 & 0.438084 &
            0.686112 & 21607104  & 0.140327 \\
        \cline{4-19} &  \\ [-6pt]
        
        \cline{4-19} \multirow{6}{*}{\textbf{(e)}} & 
        \multirow{6}{*}{\rotatebox[origin=c]{90}{\textbf{Deg Dist Err}}} & 
        \multirow{6}{*}{\rotatebox[origin=c]{90}{Privacy Budget}} & 
        0.5 &
            442.038 & 8628.05 & 278.673 & 1005.71 &
            126.952 & 12706.5 & 330.201 & 1514.28 &
            49.5045 & 19982.8 & 381.945 & 1584.75 &
            97.8611 & 40856.6 & 1836.39 \\
        \cline{4-19} &  & & 1 & 
            442.038 & 8057.41 & 281.368 & 1041.51 &
            126.952 & 11216.6 & 325.613 & 1436.38 &
            49.5045 & 19139.3 & 382.189 & 1556.61 &
            97.8611 & 38390.9 & 1859.90 \\
        \cline{4-19} &  & & 2 & 
            442.038 & 6563.77 & 278.495 & 1001.65 &
            126.952 & 10077.8 & 328.887 & 1572.53 &
            49.5045 & 15798.5 & 380.218 & 1632.92 &
            97.8611 & 32163.5 & 1871.11 \\
        \cline{4-19} &  & & 5 & 
            442.038 & 4993.38  & 278.265 & 1077.89 &
            126.952 & 7244.48  & 330.365 & 1610.96 &
            49.5045 & 13085.8 & 379.183 & 1583.31 &
            97.8611 & 29213.7 & 1881.51 \\
        \cline{4-19} &  & & 10 & 
            442.038 & 3780.87  & 277.132 & 1077.89 &
            126.952 & 5786.06  & 329.966 & 1611.00 &
            49.5045 & 9213.17  & 380.210 & 1704.28 &
            97.8611 & 25158.3 & 1873.44 \\
        \cline{4-19} &  & & 20 & 
            442.038 & 3703.73  & 278.425 & 1077.92 &
            126.952 & 6456.99  & 328.391 & 1610.96 &
            49.5045 & 8083.30  & 379.944 & 1704.31 &
            97.8611 & 14790.8 & 1914.54 \\
        \cline{4-19} &  \\ [-6pt]

        \cline{4-19} \multirow{6}{*}{\textbf{(f)}} & 
        \multirow{6}{*}{\rotatebox[origin=c]{90}{\hspace{10pt}\textbf{Betw Ctr Err}}} & 
        \multirow{6}{*}{\rotatebox[origin=c]{90}{Privacy Budget}} & 
        0.5 & 
            2054.32 & 20.1739 & 18.4373 & 8.07599 &
            857.176 & 12.5744 & 12.2628 & 14.1123 &
            1976.29 & 5.78587 & 8.04922 & 11.8353 &
            2302.32 & 3.51075 & 3.90234 \\
        \cline{4-19} &  & & 1 &  
            2054.32 & 20.1739 & 18.4304 & 8.17167 &
            857.176 & 12.5744 & 12.2626 & 14.1590 &
            1976.29 & 5.78587 & 8.04709 & 11.9462 &
            2302.32 & 3.51075 & 3.92548 \\
        \cline{4-19} &  & & 2 & 
            2054.32 & 20.1739 & 18.4330 & 8.18290 &
            857.176 & 12.5744 & 12.2639 & 14.2156 &
            1976.29 & 5.78587 & 8.04838 & 12.0002 &
            2302.32 & 3.51075 & 3.93997 \\
        \cline{4-19} &  & & 5 & 
            2054.32 & 20.1739 & 18.4228 & 8.19799 &
            857.176 & 12.5744 & 12.2551 & 14.2188 &
            1976.29 & 5.78587 & 8.04800 & 12.0211 &
            2302.32 & 3.51075 & 3.94813 \\
        \cline{4-19} &  & & 10 & 
            2054.32 & 20.1739 & 18.4214 & 8.19079 &
            857.176 & 12.5744 & 12.2568 & 14.2147 &
            1976.29 & 5.78587 & 8.04678 & 12.0278 &
            2302.32 & 3.51075 & 3.94602 \\
        \cline{4-19} &  & & 20 &  
            2054.32 & 20.1739 & 18.4264 & 8.20247 &
            857.176 & 12.5744 & 12.2592 & 14.2279 &
            1976.29 & 5.78587 & 8.04755 & 12.0332 &
            2302.32 & 3.51075 & 3.94666 \\
        \cline{4-19} &  \\ [-6pt]

        \cline{4-19} \multirow{6}{*}{\textbf{(g)}} & 
        \multirow{6}{*}{\rotatebox[origin=c]{90}{\hspace{2pt}\textbf{Clust Coef Err}}} & 
        \multirow{6}{*}{\rotatebox[origin=c]{90}{Privacy Budget}} & 
        0.5 &
            434.691 & 5.18376 & 6.29051 & 5.18376 &
            486.607 & 5.07155 & 6.12970 & 5.07129 &
            395.351 & 48.3142 & 49.1128 & 48.3142 &
            441.921 & 134.423 & 134.423 \\
        \cline{4-19} &  & & 1 & 
            434.691 & 5.18376 & 6.28247 & 5.18376 &
            486.607 & 5.07155 & 6.12061 & 5.07137 &
            395.351 & 48.3142 & 49.1124 & 48.3142 &
            441.921 & 134.423 & 134.423 \\
        \cline{4-19} &  & & 2 & 
            434.691 & 5.18376 & 6.29077 & 5.18376 &
            486.607 & 5.07155 & 6.12372 & 5.07155 &
            395.351 & 48.3142 & 49.1126 & 48.3142 &
            441.921 & 134.423 & 134.423 \\
        \cline{4-19} &  & & 5 & 
            434.691 & 5.18376 & 6.28963 & 5.18376 &
            486.607 & 5.07155 & 6.12200 & 5.07155 &
            395.351 & 48.3142 & 49.1128 & 48.3142 &
            441.921 & 134.423 & 134.423 \\
        \cline{4-19} &  & & 10 &  
            434.691 & 5.18376 & 6.28678 & 5.18340 &
            486.607 & 5.07155 & 6.11949 & 5.07155 &
            395.351 & 48.3142 & 49.1123 & 48.3142 &
            441.921 & 134.423 & 134.423 \\
        \cline{4-19} &  & & 20 & 
            434.691 & 5.18376 & 6.29133 & 5.18376 &
            486.607 & 5.07155 & 6.12640 & 5.07155 &
            395.351 & 48.3142 & 49.1094 & 48.3142 &
            441.921 & 134.423 & 134.423 \\
        \cline{4-19} &  \\ [-6pt]

        \cline{4-19} \multirow{6}{*}{\textbf{(h)}} & 
        \multirow{6}{*}{\rotatebox[origin=c]{90}{\hspace{2pt}\textbf{$\boldsymbol{k}$-core Err}}} & 
        \multirow{6}{*}{\rotatebox[origin=c]{90}{Privacy Budget}} & 
        0.5 & 
            284.658 & 26.3485 & 282.548 & 3.69466 &
            727.998 & 29.4584 & 389.280 & 11.0160 &
            627.743 & 31.7819 & 707.347 & 22.5360 &
            362.641 & 57.2161 & 61.1474 \\
        \cline{4-19} &  & & 1 &  
             284.658 & 26.3484 & 282.544 & 3.71192 &
             727.998 & 29.4581 & 389.268 & 11.0890 &
             627.743 & 31.7819 & 707.321 & 23.0817 &
             362.641 & 57.2162 & 61.5461 \\
        \cline{4-19} &  & & 2 & 
             284.658 & 26.3472 & 282.554 & 3.71689 &
             727.998 & 29.4571 & 389.280 & 11.0980 &
             627.743 & 31.7817 & 707.338 & 23.3143 &
             362.641 & 57.2160 & 61.7182 \\
        \cline{4-19} &  & & 5 & 
             284.658 & 26.3462 & 282.508 & 3.71298 &
             727.998 & 29.4560 & 389.266 & 11.1158 &
             627.743 & 31.7808 & 707.328 & 23.3557 &
             362.641 & 57.2152 & 61.7814 \\
        \cline{4-19} &  & & 10 & 
            284.658 & 26.3442 & 282.532 & 3.71865 &
            727.998 & 29.4539 & 389.244 & 11.1104 &
            627.743 & 31.7784 & 707.339 & 23.3615 &
            362.641 & 57.2135 & 61.7578 \\
        \cline{4-19} &  & & 20 & 
            284.658 & 26.3377 & 282.582 & 3.71593 &
            727.998 & 29.4476 & 389.264 & 11.1192 &
            627.743 & 31.7745 & 707.319 & 23.3719 &
            362.641 & 57.2094 & 61.7276 \\
        \cline{4-19} &  \\ [-5pt]
    \end{tabular}
    \caption{Comparison with established Node-DP mechanisms. All values are reported to at least six significant figures. Values that appear identical across $\boldsymbol{\epsilon}$ for the same metric, method, and dataset are identical at machine precision. Density results are reported at $\boldsymbol{\times 10^{-7}}$, Betweenness Centrality at $\boldsymbol{\times 10^{-5}}$, Clustering Coefficient at $\boldsymbol{\times 10^{-3}}$, and $\boldsymbol{k}$-core at $\boldsymbol{\times 10^{-1}}$. Distributional errors are quantified with Wasserstein distance, Harmonic Diameter with relative error, and the remaining with absolute error.}
    \label{tab:results}
    \vspace{-5mm}
\end{table*}

Because the scale varies widely across our results, we find it more informative to report numerical results rather than plot them. We collate and present these in Table~\ref{tab:results}. As noted above, we report PrivDPR results, but mark them in italics and with ``$*$'' in the headers because of the aforementioned concerns.

The differences in graph sizes across mechanisms are immediately apparent. In particular, $\pi_v$ yields high errors in vertex and edge counts, while $\pi_e$ yields high errors in edge count only. Another independent evaluation~\cite{DSilva26} has observed and discussed these shortcomings; specifically, they tend to produce small, random, highly disconnected graphs regardless of input size. In contrast, PrivDPR has no error in the vertex count because it uses the bounded neighbouring relation; however, it shows considerably higher errors in the edge count. Our VPP mechanism balances small but non-zero errors across both vertex and edge counts. Expectedly, the effects of these errors are observably propagated to the density errors, as shown in Table~\ref{tab:results}(c). Across all datasets, the VPP mechanism yields the lowest error and accurately replicates sparsity.

On the harmonic diameter error (Table~\ref{tab:results}(d)), both $\pi_v$ and $\pi_e$ yield massive relative errors (sometimes infinite) due to their aforementioned tendency to produce highly disconnected graphs, inflating the measure. Both PrivDPR and VPP replicate reachability more accurately, consistently producing relative errors below 1. On all datasets except Rabobank, VPP yields a substantially smaller error than PrivDPR, indicating stronger average utility preservation. A potential explanation for Rabobank's different behaviour is its preprocessing: as a BFS-sampled subgraph, it may exhibit connectivity-related biases.

Because vertex and edge count errors vary widely, our distributional-error results require a more nuanced interpretation. Most established distributional distances, including the Wasserstein distance, do not account for sample size; instead, they interpret distributions in a normalised fashion. This means that, despite being highly inaccurate in some fundamental properties, errors (especially for $\pi_v$ and $\pi_e$) are calculated as lower because coarser data granularity replicates the true distribution well.

Accounting for the aforementioned effect on the $\pi_v$ and $\pi_e$ results, PrivDPR appears to achieve the best overall utility in degree distribution accuracy, as shown in Table~\ref{tab:results}(e). Across errors in betweenness centrality (Table~\ref{tab:results}(f)) and clustering coefficient distributions (Table~\ref{tab:results}(g)), our VPP mechanism remains competitive with the baselines across datasets and privacy budgets, achieving comparable or lower errors in many settings. This indicates competitive utility preservation for analyses relating to information flow and cohesion, respectively. Another clear utility advantage is observed in Table~\ref{tab:results}(h) for VPP in the $k$-core distribution. This suggests a stronger ability to preserve accuracy in measures of structural robustness and aligns with our earlier identification of $k$-core being advantageous in this setting.

We note that PrivDPR achieves competitive utility in some cases, e.g., degree distribution preservation. However, the aforementioned audit~\cite{DSilva26Audit} suggests concerns regarding its stated privacy guarantee. Thus, it is important to interpret comparisons involving PrivDPR with appropriate caution.

Overall, the results show that our VPP mechanism generally balances lower errors (thus higher utility) across most evaluated metrics simultaneously, compared with appropriately relevant and valid Node-DP baselines. Although our mechanism was based only on the degree distribution, it also achieves competitive performance on higher-order metrics, 
such as the clustering coefficient and betweenness centrality distributions. This suggests that preserving lower-order structural properties can, in some settings, help preserve higher-order ones. However, our results do not establish that this propagation is inherent to incidence-based privacy notions; its extent is likely domain-specific. Nevertheless, the results suggest that VPP can remain a viable alternative to Node-DP mechanisms even when utility is derived from higher-order metrics.

Note, VPP's utility advantages should be interpreted within the context of its intended threat model. The substantial accuracy degradation observed for $\pi_v$ and $\pi_e$ reflects the cost of protecting a larger structural contribution under Node-DP, whereas VPP intentionally adopts a more relaxed privacy target by decoupling vertex privacy from protecting all incident relationships. At the same time, VPP provides a pure DP guarantee, while all Node-DP baselines provide an approximate DP guarantee, further complicating utility comparison. Thus, our results do not suggest that VPP dominates Node-DP, but rather that substantial utility gains are possible when the privacy objective is centred on vertices rather than complete incident neighbourhoods. A secondary evaluation comparing various DP notions under the same synthesis procedure is provided in App.~\ref{secondary-evaluation}.

\section{Limitations and Future Directions}\label{future-directions}
We identify several limitations of our work that motivate future research. First, our scope is restricted to undirected graphs; extending Incidence-DP to directed graphs could build on ideas from Out-link Privacy~\cite{Task14} and is a natural direction for future work. Second, we do not consider the privacy of graph attributes, despite their prevalence in real-world graph datasets. Jointly privatising structure and attributes presents additional challenges, particularly due to their correlations. While this has been studied under Edge-DP~\cite{Jorgensen16, Chen20}, extending these analyses to other privacy notions remains largely unexplored. Third, although we derive DP sensitivity bounds for assortativity in the centralised setting, the results are not tight. Obtaining tighter bounds remains open. Fourth, our work inherits limitations common to graph privacy more broadly. Like existing graph DP notions, it does not explicitly account for strong dependencies between graph records, which can influence privacy in some applications~\cite{Kifer11}. The impact of this limitation depends on the domain. Finally, Incidence-DP's flexibility motivates investigating its applicability beyond VPP and the settings considered in this work. In particular, decentralised graph settings may provide promising applications, where the ability to tailor the protected unit could offer practical advantages.

\section{Conclusion}\label{conclusions}
Existing graph DP notions typically require practitioners to protect either relationships or vertices with all incident relationships. We argued that these are not the only meaningful privacy targets in graph data and showed that incidences provide a more fundamental structural perspective for studying graph privacy. This perspective revealed a previously unexplored privacy regime and motivated VPP, a notion that protects vertices without requiring the protection of all incident edges, and that naturally extends to several real-world applications. Our theoretical and empirical results suggest that decoupling vertex privacy from incident edges can substantially improve utility when privacy concerns focus on vertices rather than relationships. Broadly, our incidence framework provides a flexible foundation for designing privacy models that align protected units with application-specific privacy requirements.

\appendix

\begin{acks}
This research was supported by the Commonwealth through an Australian Government Research Training Program Scholarship.\footnote{DOI: \href{https://doi.org/10.82133/C42F-K220}{10.82133/C42F-K220}} The authors also thank UNSW and the anonymous reviewers.
\end{acks}

\begin{ethics} %
This research does not involve human participants, user studies, or the collection of personal data. We conducted all experiments on existing datasets in accordance with their respective terms of use. Consequently, we did not submit this work to an institutional ethics review board or other external ethics panel.
\end{ethics}

\begin{openscience} %
To support open science and facilitate further research, we have made the artefacts associated with this work publicly available.\textsuperscript{\ref{fn:repo}} The released artefacts include dataset preprocessing scripts, implementations of the proposed privacy mechanism, evaluation scripts, and experimental results.
\end{openscience}

\begin{ai} %
AI-based tools were used to assist with proofreading, improving the clarity and flow of the text, and to assist with formatting in \LaTeX{}. AI-based tools were not used as part of the research methodology or for generating scientific claims, results, analyses, or conclusions. The authors have manually verified and take full responsibility for the accuracy, originality, and integrity of the output of all AI-based tools used in this work.
\end{ai}

\bibliographystyle{ACM-Reference-Format}
\bibliography{references}

\section{Proofs}\label{appendix.proofs}

\begin{proof}[Proof for Proposition~\ref{prop:recovery-of-edge-dp}]
    \phantomsection
    \label{proof:recovery-of-edge-dp}
    Adding or removing an edge corresponds exactly to adding or removing its two endpoint incidences. Conversely, adding or removing two incidences belonging to the same edge induces exactly one edge addition or removal. Therefore, the resulting neighbouring relation is identical to that of Edge-DP.%
\end{proof}

\begin{proof}[Proof for Proposition~\ref{prop:recovery-of-node-dp}]
    \phantomsection
    \label{proof:recovery-of-node-dp}
Suppose $G$ and $G'$ differ by the addition or removal of a vertex $v$ and all incident edges. Exactly $d_v$ edges and hence $2d_v$ incidences are added or removed, while $|V|$ changes by 1. Thus $R(G)$ and $R(G')$ are neighbouring. 

Conversely, if $R(G)$ and $R(G')$ are neighbouring, then the incidence representations differ by exactly the incidences induced by a single vertex and its incident edges, together with a unit change in $|V|$. Since $\text{Inc}(G)$ determines the entire non-isolated structure of the graph and $|V|$ determines the number of isolated vertices, this corresponds exactly to the addition or removal of one vertex and all its incident edges. Hence $G$ and $G'$ are neighbours under Node-DP.
\end{proof}

\begin{proof}[Proof for Theorem~\ref{th:dd-idp}]
    \phantomsection
    \label{proof:dd-idp}
Upon removing an incidence, the degree of some vertex $v$ changes from $d_v$ to $d_v - 1$. The count of $d_v$ decreases by 1, the count of $d_v'$ increases by 1, and all other counts remain unchanged. Therefore, $|P(G) - P(G')| = |-1| + |1| = 2$. The additive case follows by swapping $G$ and $G'$.
\end{proof}

\begin{proof}[Proof for Theorem~\ref{th:dd-vmdp}]
    \phantomsection
    \label{proof:dd-vmdp}
    All incidences are on the same vertex $v$ in VPP; thus, adding or removing $ v$ cannot affect the degrees of any other vertex. When $ v$ is added or removed, with degree $d_v$, only the count of $d_v$ changes by 1. Thus, $|P(G) - P(G')| = 1$.
\end{proof}

\begin{proposition}[Joint Degree Distribution Sensitivity under Node-DP with Bounded Degree]\label{prop:jdd-ndp}
Let $G' = G \setminus \{v\}$ for some vertex $v$ with degree $d_v$. Then, $|\delta Q| \le 2\Delta^2 - \Delta$.
\end{proposition}
\begin{proof}[Proof for Proposition~\ref{prop:jdd-ndp}]
    Upon the removal of $v$ from $G$, $Q(G')$ has $d_v$ fewer counts than $Q(G)$ because $d_v$ adjacencies are destroyed; furthermore, each of the degrees of the neighbours $w \in N_{G}(v)$ is decremented, so for each surviving $u \in N_{G'}(w)$, the count of $\{d_w, d_u\}$ is decremented and the count of $\{d_{w}-1, d_u\}$ is incremented. Therefore, $|Q(G) - Q(G')| = d_v + (|-1| + |1|) \cdot | \bigcup_{w \in N_G(v)} N_{G'}(w) |$. Since $d_v = |N_G(v)| \le \Delta$ and $|N_{G'}(w)| \le \Delta-1$ for all $w$, 
    \begin{equation}
        |Q(G) - Q(G')| \le 2\Delta^2 - \Delta.
    \end{equation}
The additive case follows by swapping $G$ and $G'$.
\end{proof}

\begin{proof}[Proof for Theorem~\ref{th:jdd-idp}]
    \phantomsection
    \label{proof:jdd-idp}
Upon removing one incidence, there are two cases to consider: a full-edge becomes a half-edge, or a half-edge is removed. In either case, only the degree of vertex $v$ changes; thus, the following is applicable to both cases.

Since the removal of $(v, e)$, $v \in \psi(e)$ destroys at most $1$ adjacency, the count of $\{d_v, d_u\}$ is decremented by at most $1$. Additionally, each of the counts of $\{d_v, d_w\}$, where $w \in N(v) \setminus \{u\}$, is decremented, and each of the counts of $\{d_v-1, d_w\}$ is incremented. Therefore, $Q(G) - Q(G') = 1 + 2(d_v - 1)$. Since $d_v \le \Delta$,
\begin{equation}
    |Q(G)-Q(G')| \le 2\Delta-1
\end{equation}
The additive case follows by swapping $G$ and $G'$.
\end{proof}

\begin{proof}[Proof for Theorem~\ref{th:jdd-vmdp}]
    \phantomsection
    \label{proof:jdd-vmdp}
All incidences are on the same vertex $v$ in VPP; thus, adding or removing $ v$ cannot affect the degrees of any other vertex. Since $d_v \le \Delta$, adding or removing $v$ and its incidences can create or destroy at most $\Delta$ adjacencies to other vertices. The degrees of those other vertices, however, do not change, as the affected incidences are only on $v$; thus, no other entries are affected. Thus, $|Q(G)-Q(G')| \le \Delta$.
\end{proof}

\paragraph{Note for Theorems~\ref{th:ass-edp} and~\ref{th:ass-ndp}}
To approach assortativity, we introduce the following definitions:
\begin{equation}\label{eq:smt}
    S = \sum_{(u,v)\in E} d_u d_v, \quad M = \sum_{v \in V} d_v^2, \quad T = \sum_{v \in V} d_v^3.
\end{equation}
Since each vertex $v$ appears as an endpoint in exactly $d_v$ edges, note that $\sum_{(u,v) \in E}(d_u + d_v) = M$ and $\sum_{(u,v) \in E}(d_u^2 + d_v^2) = T$ yield the form $r = N/D$, where:
\begin{equation}\label{eq:nddefs}
    N = 4|E|S - M^2, \quad D = 2|E|T - M^2 = 4|E|^2\sigma^2
\end{equation}
where $\sigma^2 = \text{Var}_{e \sim G}(d_e)$. We restrict throughout to non-regular graphs (i.e., $\sigma^2 > 0$). Using the facts that $d_v \le \Delta$ and $\sum_{v \in V} d_v = 2|E|$, we have the following bounds:
\begin{equation}\label{eq:smtbounds}
    S \le |E|\Delta^2, \quad M \le 2|E|\Delta, \quad T \le 2|E|\Delta^2.
\end{equation}
\begin{lemma}\label{lemma:ratio}
    \begin{equation}
        |\delta r| \le \frac{|\delta N| + |\delta D|}{D(G')}.
    \end{equation}
    \begin{proof}
        Using $N = rD$, cross multiplication gives $r(G') - r(G) = (\delta N - r \delta D)/D(G')$. The bound follows from $|r| \le 1$.
    \end{proof}
\end{lemma}

\begin{proof}[Proof for Theorem~\ref{th:ass-edp}]
    \phantomsection
    \label{proof:ass-edp}
    See the preceding note for definitions.
    Set $d_u' = d_u-1$ and $d_v' = d_v - 1$. Then,
    \begin{equation}
        |\delta M| = 2(d_u + d_v - 1) \le 4\Delta,
    \end{equation}
    \begin{equation}
        |\delta T| = 3(d_u^2 + d_v^2) - 3(d_u + d_v) + 2 \le 3(d_u^2 + d_v^2) \le 6\Delta^2
    \end{equation}
    for $d_u, d_v \ge 1$. Removing $e^*$ eliminates $d_ud_v$ from $S$ and decreases each remaining edge-product at $u$ and $v$ by $d_w$, giving $\delta S = -d_ud_v - \sum_{w \in N(u)\setminus v} d_w - \sum_{w \in N(v)\setminus u} d_w$, therefore:
    \begin{equation}
        |\delta S| \le \Delta^2 + 2(\Delta - 1)\Delta \le 3\Delta^2.
    \end{equation}
    
    From Eq.~\ref{eq:nddefs}, $\delta N = -4S + 4|E'|\delta S - 2M \delta M - (\delta M)^2$ and $\delta D = -2T + 2|E'|\delta T - 2M \delta M - (\delta M)^2$. 
    
    By Eq.~\ref{eq:smtbounds}, we have that $4S + 4|E'||\delta S| \le 4|E|\Delta^2 + 12|E|\Delta^2=16|E|\Delta^2$, and that $2T + 2|E'||\delta T| \le 4|E|\Delta^2 + 12|E|\Delta^2 = 16|E|\Delta^2$, and that $2M|\delta M| \le 16|E|\Delta^2$ and $(\delta M)^2 \le 16 \Delta^2$. Then,
    \begin{equation}
        |\delta N|, |\delta D| \le (32|E| + 16)\Delta^2.
    \end{equation}
    Since $|D(G')| = 4(|E|-1)^2 \sigma'^2$, Lemma~\ref{lemma:ratio} gives:
    \begin{equation}
        |\delta r| \le \frac{2(32|E| + 16)\Delta^2}{4(|E|-1)^2 \sigma'^2} = \frac{(16|E| + 8)\Delta^2}{(|E|-1)^2 \sigma'^2}.
    \end{equation}
    The case where $G' = G \cup \{e^*\}$ follows by swapping $G$ and $G'$.
\end{proof}

\begin{proof}[Proof for Theorem~\ref{th:ass-ndp}]
    \phantomsection
    \label{proof:ass-ndp}
See the preceding note for definitions.
Removing $v$ is equivalent to sequentially removing its $k$ incident edges, then removing the isolated $v$. The latter step does not contribute to the assortativity calculation. Following the decomposition of $k$ edge changes, by the triangle inequality, $|\delta r| \le \sum_{i=0}^{k-1} |r(G_{i+1}) - r(G_{i})|$. At step $i$, $G_i$ has $|E_i| = |E|-i$ edges and maximum degree $\le \Delta$. Applying Theorem~\ref{th:ass-edp}, then bounding $16|E_i|+8 \le 16|E| + 8$ and $(|E_i|-1)^2 \ge (|E|-k)^2 \ge (|E|-\Delta)^2$:
\begin{equation}
    |r(G_{i+1}) - r(G_i)| \le \frac{(16|E| + 8)\Delta^2}{(|E|-\Delta)^2\sigma'^2}.
\end{equation}
Summing over $k \le \Delta$ steps gives the result. The case where $G' = G \cup \{v\}$ follows by swapping $G$ and $G'$.
\end{proof}

\paragraph{Note for Theorems~\ref{th:ass-idp} and~\ref{th:ass-vmdp}}
As mentioned in Sec.~\ref{applications-and-evaluations.queries}, local degrees include half-edges, while connectivity remains dependent on $E_F$. Accordingly, for the following Theorems~\ref{th:ass-idp} and \ref{th:ass-vmdp}, we write $d_x:= d_x^T$, use $d_x^F$ to refer to the full-edge degree of $x$, and denote $E:= E_F$. This requires adapting the prior identities from Eq.~\ref{eq:smt}. For Theorems~\ref{th:ass-idp} and \ref{th:ass-vmdp}, we redefine the following under the new $d_x$ and $|E|$ notations:
\begin{equation}
    S = \sum_{(u, v) \in E}d_u d_v, \quad M = \sum_{(u, v) \in E} (d_u + d_v), \quad T = \sum_{(u, v) \in E} (d_u^2 + d_v^2),
\end{equation}
With this, Eq.~\ref{eq:nddefs} remains satisfied, and since $d_v \le \Delta$, Eq.~\ref{eq:smtbounds} and Lemma~\ref{lemma:ratio} hold.

\begin{proof}[Proof for Theorem~\ref{th:ass-idp}]
    \phantomsection
    \label{proof:ass-idp}
    See the preceding note for clarification of notation and definitions.
    There are two cases to consider. Case A: removing $(v, e)$ where $u, v \in \psi(e)$, and $e$ is a full edge and becomes a half-edge at $u$, so $|E'| = |E| - 1$, $d_v' = d_v - 1$, and $d_u' = d_u$; and Case B: removing $(v, e)$  where $v \in \psi(e)$ and $e$ is a half-edge at $v$, so $|E'| = |E|$, $d_v' = d_v - 1$, and no other vertices are affected. We first consider Case A. Accounting for the changes,
    \begin{equation}
        \delta S = -d_ud_v - \sum_{w \in N(v)\setminus\{u\}} d_w, \quad |\delta S| \le \Delta^2 + (\Delta - 1)\Delta \le 2\Delta^2,
    \end{equation}
    \begin{equation}
        \delta M = -(d_u + d_v) - (d_v^F - 1) , \quad |\delta M| \le 2\Delta + \Delta = 3\Delta
    \end{equation}
    \begin{equation}
    \begin{split}
        \delta T = -(d_u^2 + d_v^2) + (d_v^F-1)(-2d_v+1), \\ |\delta T| \le 2\Delta^2 + (\Delta - 1)(2\Delta - 1) \le 4\Delta^2.
    \end{split}
    \end{equation}
    
    From Eq.~\ref{eq:nddefs}, $\delta N = -4S + 4|E'|\delta S - 2M\delta M - (\delta M)^2$ and $\delta D = -2T + 2|E'|\delta T - 2M\delta M - (\delta M)^2$. By Eq.~\ref{eq:smtbounds}, $4S + 4|E'||\delta S| \le 4|E|\Delta^2 + 8|E|\Delta^2$, $2T + 2|E'||\delta T| \le 4|E|\Delta^2 + 8|E|\Delta^2$, and $2M|\delta M| + (\delta M)^2 \le 12|E|\Delta^2 + 9\Delta^2$. Then,
    \begin{equation}
        |\delta N|, |\delta D| \le (24|E| + 9)\Delta^2.
    \end{equation}
    
    Since $|D(G')| = 4(|E| - 1)^2 \sigma'^2$,
    \begin{equation}\label{eq:assortativity-idp-bound}
        |\delta_\text{A}r| \le \frac{(24|E| + 9)\Delta^2}{2(|E| - 1)^2 \sigma'^2}.
    \end{equation}
    
    For Case B, the only change is $d_v' = d_v - 1$. Then,
    \begin{equation}
        \delta S = - \sum_{w \in N(v)} d_w, \quad |\delta S| \le d_v^F \Delta \le \Delta^2,
    \end{equation}
        \begin{equation}
        \delta M = - d_v^F, \quad |\delta M| \le \Delta
    \end{equation}
    \begin{equation}
        \delta T = d_v^F (-2d_v + 1), \quad |\delta T| \le \Delta(2\Delta-1) \le 2\Delta^2.
    \end{equation}
    
    Since $|E|=|E'|$ and from Eq.~\ref{eq:nddefs}, $\delta N = 4|E| \delta S - 2M \delta M - (\delta M)^2$, and $\delta D = 2|E|\delta T - 2M\delta M - (\delta M)^2$. By Eq.~\ref{eq:smtbounds}, $4|E||\delta S| \le 4|E|\Delta^2$, $2M|\delta M| \le 4|E|\Delta^2$, $(\delta M)^2 \le \Delta^2$, and $2|E||\delta T| \le 4|E|\Delta^2$. Then,
    \begin{equation}
        |\delta N|, |\delta D| \le (8|E| + 1)\Delta^2.
    \end{equation}
    
    Since $|D(G')| = 4|E|^2\sigma'^2$,
    \begin{equation}
        |\delta_\text{B}r| \le \frac{(8|E| + 1)\Delta^2}{2|E|^2\sigma'^2},
    \end{equation}
    for which $|E| > \Delta$ is dominated by Case A, which provides the overall bound.
\end{proof}
    
\begin{proof}[Proof for Theorem~\ref{th:ass-vmdp}]
    \phantomsection
    \label{proof:ass-vmdp}
    See the preceding note for clarification of notation and definitions. Note that the result is a conservative upper bound, not necessarily tight sensitivity.

    Removing $v$ under VPP is equivalent to removing its $k$ local incidences, then removing the isolated $v$. Since the latter step does not contribute to the assortativity calculation, every VPP neighbour transition decomposes into the sequence of incidence changes analysed below, with the decomposition connecting the same pair of neighbouring graphs. By repeatedly applying the triangle inequality, the cumulative change along this sequence upper bounds the corresponding atomic VPP change.
        
    Following the decomposition of $k$ incidence changes, by the triangle inequality, $|\delta r| \le \sum_{i=0}^{k-1} |r(G_{i+1})-r(G_i)|$. The bound is maximised when all $k$ steps destroy full-edges, giving $|E_i| = |E|-i$ at step $i$. Applying Theorem~\ref{th:ass-idp} at each step, then bounding $24|E_i| + 9 \le 24|E|+9$ and $(|E_i|-1)^2 \ge (|E|-k)^2 \ge (|E|-\Delta)^2$:
    \begin{equation}
        |r(G_{i+1})-r(G_i)| \le \frac{(24|E| + 9)\Delta^2}{2(|E|-\Delta)^2\sigma'^2}.
    \end{equation}
    Summing over $k \le \Delta$ steps gives the result.
\end{proof}

\vspace{1mm}

\section{Edge Subdivision and Merging Algorithms}\label{appendix.edge-subdivision-and-merging}
We provide all edge subdivision and merging algorithms referred to in Sec.~\ref{incidence-dp.mechanism-design}. $S_\mathcal{G}$ (Alg.~\ref{alg:edge-subdivision-g}) and $S_\mathcal{G}^{-1}$ (Alg.~\ref{alg:edge-merging-g}) are the respective edge subdivision and merging operations on standard graphs, while $S_\mathcal{H}$ (Alg.~\ref{alg:edge-subdivision-h}) and $S_\mathcal{H}^{-1}$ (Alg.~\ref{alg:edge-merging-h}) are the respective subdivision and merging operations adapted for graphs with half-edges.

\begin{algorithm}
    \caption{Edge Subdivision ($S_{\mathcal{G}}: \mathcal{G} \to \mathcal{S}$)}\label{alg:edge-subdivision-g}
    \KwIn{$G = (V, E, s_1, s_2)$, where $G \in \mathcal{G}$}
    \KwOut{Bipartite graph $G'$, where $G' \in \mathcal{S} \subset \mathcal{G}$}
    $W \gets \emptyset$\;
    $E' \gets \emptyset$\;
    \For{$(u, v) \in E$}{
        Let $x_{uv} := (u, v)$ be a vertex that shall represent $(u,v)$\;
        $W \gets W \cup \{x_{uv}\}$\;
        $E' \gets E' \cup \{(u,x_{uv}),(x_{uv}, v)\}$\;
    }
    \Return{$G' = (V \cup W, E')$}
\end{algorithm}

\begin{algorithm}
    \caption{Edge Merging ($S_{\mathcal{G}}^{-1}: \mathcal{S} \to \mathcal{G}$)}\label{alg:edge-merging-g}
    \KwIn{Bipartite graph $G = (V \cup W, E)$, where $G \in \mathcal{S} \subset \mathcal{G}$}
    \KwOut{$G' = (V, E')$, where $G' \in \mathcal{G}$}
    $E' \gets \emptyset$\;
    \For{$(u, w), (w, v) \in E$ \textnormal{where} $u, v \in V$ \textnormal{and} $w \in W$}{
        $E' \gets E' \cup \{(u, v)\}$\;
    }
    \Return{$G' = (V, E')$}
\end{algorithm}

\begin{algorithm}
    \caption{Edge Subdivision ($S_{\mathcal{H}}: \mathcal{H} \to \mathcal{S'}$)}\label{alg:edge-subdivision-h}
    \KwIn{$G = (V, E, s_1, s_2)$, where $G \in \mathcal{H}$}
    \KwOut{Bipartite graph $G'$, where $G' \in \mathcal{S'} \subset \mathcal{G}$}
    $W \gets \emptyset$\;
    $E' \gets \emptyset$\;
    \For{$(u, v) \in E$}{ %
        Let $w_{uv} := (u, v)$ be a vertex that shall represent $(u,v)$\;
        $W \gets W \cup \{w_{uv}\}$\;
        \If{$s_1(u) \in V$ \textnormal{or} $s_2(u) \in V$}{
            $E' \gets E' \cup \{(u,w_{uv})\}$\;
        }
        \If{$s_1(v) \in V$ \textnormal{or} $s_2(v) \in V$}{
            $E' \gets E' \cup \{(w_{uv}, v)\}$\;
        }
    }
    \Return{$G' = (V \cup W, E')$}
\end{algorithm}

\newcommand{\mycomment}[1]{%
  \hfill{\footnotesize\normalfont\itshape#1}%
}

\begin{algorithm}
    \caption{Edge Merging ($S_{\mathcal{H}}^{-1}: \mathcal{S'} \to \mathcal{H}$)}\label{alg:edge-merging-h}
    \KwIn{Bipartite graph $G = (V \cup W, E)$, where $G \in \mathcal{S'} \subset \mathcal{G}$}
    \KwOut{$G' = (V, E', s_1, s_2)$, where $G' \in \mathcal{H}$}
    Let $s_1, s_2: E' \rightharpoonup V$ be empty partial functions,
        i.e., $\mathrm{dom}(s_1) = \mathrm{dom}(s_2) = \emptyset$\;
    $E' \gets \emptyset$\;
    \For{$w \in W$}{
        Let $N(w) = \{u \in V \mid (u,w) \in E\}$\;
        \If{$|N(w)| = 2$}{ %
            Let $\{u, v\} = N(w)$\;
            Let $e_{uv}$ represent the edge $(u, v)$\;
            $s_1 \gets s_1 \oplus \{e_{uv} \mapsto u\}$\;
            $s_2 \gets s_2 \oplus \{e_{uv} \mapsto v\}$\;
            $E' \gets E' \cup \{ (u, v) \}$\;
        }
        \ElseIf{$|N(w)| = 1$}{ %
            Let $\{u\} = N(w)$\;
            Let $e_{u}$ represent the half-edge on vertex $u$\;
            $s_1 \gets s_1 \oplus \{e_u \mapsto u\}$\;
            \mycomment{$s_2(e_u)$ is left undefined, i.e., $s_2(e_u)\uparrow$, where $e_u$ is a half-edge.}
            
            $E' \gets E' \cup \{ e_u \}$\;
        }
    }
    \Return{$G' = (V, E', s_1, s_2)$}
\end{algorithm}

\clearpage
\section{Definitions of Metrics}\label{appendix.metrics-definitions}
Formal definitions of the metrics used in our evaluation are provided in Table~\ref{tab:metrics}. Additionally, because computing exact betweenness centralities at our scale is computationally expensive~\cite{Leskovec06}, we use an approximation algorithm~\cite{Riondato14} with parameters set to ensure errors within 1\% of the true values.

\begin{table}[h]
    \footnotesize
    \centering
    \newcolumntype{C}[1]{>{\centering\arraybackslash}m{#1}}
    \setlength{\tabcolsep}{3pt}
    \renewcommand{\arraystretch}{2} %
    \begin{tabular}{|C{1.4cm}|C{2.75cm}|C{3.35cm}|}%
         \hline \textbf{Metric} & \textbf{Formula} & \textbf{Additional Notes} \\
         \hline (Undirected) Density$(G)$ & $\displaystyle \frac{|E|}{(|V|(|V|-1))/2}$ & \\
         \hline Harmonic Diameter$(G)$ & $\displaystyle \frac{|\text{SD}|}{\sum_{x \in \text{SD}}x^{-1}}$ & SD is the multiset of shortest distances between all pairs of vertices. \\
         \hline Betweenness Centrality$(v)$ & $\displaystyle \sum_{s,t \in V \times V} \frac{|\text{SP}(s, t | v)|}{|\text{SP}(s,t)|}$ & $\text{SP}(s, t)$ is the set of shortest paths from $s$ to $t$. Here, ``$|v$'' means ``via $v$''.\\
         \hline Clustering Coefficient$(v)$ & $\displaystyle \frac{2|T(v)|}{d_v(d_v-1)}$ & $T(v)$ is the set of triangles through vertex $v$.\\
         \hline Core Number$(v)$ & $\displaystyle \max\{k \in \mathbb{N}: v \in C_k(G)\}$ & $C_k(G)$ is the $k$-core of $G$, i.e. the maximal induced subgraph of $G$ in which every vertex has degree at least $k$. \\
         \hline
    \end{tabular}
    \caption{Formal definitions of graph metrics used in Sec.~\ref{applications-and-evaluations}.}
    \label{tab:metrics}
\end{table}

\section{Comparative Evaluation of Differing Neighbouring Relations}\label{secondary-evaluation}

\begin{table*}[!ht]
    \footnotesize
    \centering
    \setlength{\tabcolsep}{2.5pt}
    \begin{tabular}{ccc|r||cccc||cccc||cccc||cccc|}
        \multicolumn{4}{c}{} & \multicolumn{4}{c}{\textbf{Gnutella25}} & \multicolumn{4}{c}{\textbf{Digg}}  & \multicolumn{4}{c}{\textbf{Rabobank}}  & \multicolumn{4}{c}{\textbf{Epinions}} \\

        \cline{4-20} \multirow{7}{*}{\textbf{(a)}} & 
        \multirow{7}{*}{\rotatebox[origin=c]{90}{\textbf{$\boldsymbol{|V|}$ Err}}} & 
        \multirow{7}{*}{\rotatebox[origin=c]{90}{Privacy Budget}} & $\boldsymbol{\epsilon}$ &
        \textbf{E-DP} & \textbf{N-DP} & \textbf{I-DP} & \textbf{VPP} &
        \textbf{E-DP} & \textbf{N-DP} & \textbf{I-DP} & \textbf{VPP} &
        \textbf{E-DP} & \textbf{N-DP} & \textbf{I-DP} & \textbf{VPP} &
        \textbf{E-DP} & \textbf{N-DP} & \textbf{I-DP} & \textbf{VPP} \\
        \noalign{\vskip0.25pt}\cline{4-20}\noalign{\vskip-1pt}\cline{4-20}\noalign{\vskip0.75pt}  & & & 0.5 & 
                0.000 & 24.200  & 0.000 & 15.800   &
                0.000 & 35.100  & 0.000 & 19.900   &
                0.000 & 34.200  & 0.000 & 25.700   &
                0.000 & 32.900  & 0.000 & 12.900  \\
        \cline{4-20}  & & & 1 & 
                0.000 & 16.400  & 0.000       & 7.600   &
                0.000 & 24.200  & 0.000       & 11.800   &
                0.000 & 26.700  & 0.000       & 9.500   &
                0.000 & 25.800  & 0.000 & 10.600 \\
        \cline{4-20}  & & & 2 & 
                0.000 & 8.700  & 0.000       & 6.200    &
                0.000 & 11.500  & 0.000       & 6.300    &
                0.000 & 6.700  & 0.000       & 5.900    &
                0.000 & 9.300  & 0.000 & 5.900    \\
        \cline{4-20}  & & & 5 & 
                0.000 & 3.000   & 0.000      & 2.200    &
                0.000 & 4.200   & 0.000       & 1.000    &
                0.000 & 2.400   & 0.000       & 2.500    &
                0.000 & 2.500   & 0.000 & 3.000    \\
        \cline{4-20}  & & & 10 & 
                0.000 & 2.500   & 0.000      & 1.000    &
                0.000 & 0.900   & 0.000      & 1.300    &
                0.000 & 1.500   & 0.000      & 0.100    &
                0.000 & 2.000   & 0.000 & 0.500    \\
        \cline{4-20}  & & & 20 & 
                0.000 & 0.900  & 0.000      & 0.300   &
                0.000 & 0.700   & 0.000       & 0.000    &
                0.000 & 0.900   & 0.000       & 0.400    &
                0.000 & 0.800   & 0.000  & 0.300    \\
        \cline{4-20} \\ [-6pt]
 
        \cline{4-20} 
        \multirow{6}{*}{\textbf{(b)}} & 
        \multirow{6}{*}{\rotatebox[origin=c]{90}{\textbf{$\boldsymbol{|E|}$ Err}}} & 
        \multirow{6}{*}{\rotatebox[origin=c]{90}{Privacy Budget}} & 
         0.5 & 
            27.600 & 1427.400 & 26.400 & 26.300 &
            29.300 & 8938.100 & 37.800 & 39.000 &
            74.000 & 26421.100 & 52.400 & 48.600 &
            209.300 & 71597.000 & 181.800 & 173.100 \\
        \cline{4-20} &   & & 1 &  
            28.500 & 833.200 & 25.800 & 22.300 &
            43.200 & 3351.600 & 37.700 & 37.700 &
            51.200 & 27341.100 & 48.900 & 44.000 &
            183.300 & 16553.800 & 174.400 & 168.800 \\
        \cline{4-20} &   & & 2 & 
            27.900 & 410.600 & 25.400 & 24.900 &
            36.600 & 2739.100 & 35.500 & 36.600 &
            49.700 & 6726.300 & 46.100 & 45.800 &
            173.200 & 7148.800 & 166.900 & 173.500 \\
        \cline{4-20} &   & & 5 & 
            26.600 & 297.100 & 24.600 & 25.400 &
            35.000 & 730.000 & 35.100 & 37.300 &
            43.500 & 4378.900 & 42.500 & 43.900 &
            166.100 & 5204.700 & 164.500 & 163.200 \\
        \cline{4-20} &   & & 10 &  
            26.000 & 142.600 & 24.300 & 25.200 &
            31.900 & 308.200 & 36.400 & 33.900 &
            39.300 & 1656.400 & 40.900 & 40.500 &
            161.800 & 2662.900 & 163.200 & 167.800 \\
        \cline{4-20} &   & & 20 & 
            24.900 & 58.000 & 27.600 & 24.000 &
            34.600 & 310.400 & 32.600 & 36.400 &
            41.400 & 1625.800 & 42.400 & 42.000 &
            172.400 & 1499.300 & 168.500 & 168.400 \\
        \cline{4-20} &  \\ [-6pt]

        \cline{4-20} \multirow{6}{*}{\textbf{(c)}} & 
        \multirow{6}{*}{\rotatebox[origin=c]{90}{\textbf{Density Err}}} & 
        \multirow{6}{*}{\rotatebox[origin=c]{90}{Privacy Budget}} & 
        0.5 &
            1.079 & 53.375 & 1.032 & 2.802 &
            0.670 & 202.722 & 0.865 & 2.806 &
            0.591 & 210.497 & 0.419 & 1.408 &
            0.434 & 147.909 & 0.377 & 0.417 \\
        \cline{4-20} &  & & 1 & 
            1.115 & 34.492 & 1.009 & 1.537 &
            0.988 & 77.955 & 0.862 & 1.135 &
            0.409 & 218.709 & 0.391 & 0.621 &
            0.380 & 34.369 & 0.361 & 0.328 \\
        \cline{4-20} &  & & 2 & 
            1.091 & 15.783 & 0.993 & 1.071 &
            0.837 & 63.009 & 0.812 & 1.374 &
            0.397 & 53.601 & 0.368 & 0.493 &
            0.359 & 14.797 & 0.346 & 0.284 \\
        \cline{4-20} &  & & 5 & 
            1.040 & 11.920 & 0.962 & 0.993 &
            0.800 & 16.906 & 0.803 & 0.853 &
            0.347 & 34.919 & 0.340 & 0.356 &
            0.344 & 10.794 & 0.341 & 0.311 \\
        \cline{4-20} &  & & 10 & 
            1.017 & 5.408 & 0.950 & 1.023 &
            0.730 & 6.957 & 0.833 & 0.867 &
            0.314 & 13.285 & 0.327 & 0.319 & 
            0.335 & 5.530 & 0.338 & 0.350 \\
        \cline{4-20} &  & & 20 & 
            0.974 & 2.325 & 1.079 & 0.920 &
            0.791 & 7.165 & 0.746 & 0.833 &
            0.331 & 12.953 & 0.339 & 0.336 &
            0.357 & 3.111 & 0.349 & 0.342 \\
        \cline{4-20} &  \\ [-6pt]

        \cline{4-20} \multirow{6}{*}{\textbf{(d)}} & 
        \multirow{6}{*}{\rotatebox[origin=c]{90}{\textbf{Harm Diam Err}}} & 
        \multirow{6}{*}{\rotatebox[origin=c]{90}{Privacy Budget}} & %
        0.5 &
            0.711 & 0.293 & 0.760 & 0.783 &
            2.135 & 0.486 & 2.226 & 2.254 &
            3.748 & 1.290 & 4.083 & 4.212 &
            1.272 & 0.249 & 1.355 & 1.378 \\
        \cline{4-20} &  & & 1 & 
            0.757 & 0.382 & 0.793 & 0.798 &
            2.213 & 0.659 & 2.255 & 2.270 &
            4.047 & 1.097 & 4.236 & 4.309 &
            1.344 & 0.234 & 1.378 & 1.392 \\
        \cline{4-20} &  & & 2 & 
            0.787 & 0.537 & 0.803 & 0.801 &
            2.251 & 0.734  & 2.275 & 2.282 &
            4.213 & 0.923 & 4.321 & 4.356 &
            1.377 & 0.207 & 1.394 & 1.399 \\
        \cline{4-20} &  & & 5 & 
            0.798 & 0.602 & 0.799 & 0.803&
            2.275 & 1.151  & 2.283 & 2.285 &
            4.324 & 1.026 & 4.368 & 4.378 &
            1.395 & 0.155  & 1.402 & 1.403 \\
        \cline{4-20} &  & & 10 & 
            0.801 & 0.693 & 0.803 & 0.803 &
            2.282 & 1.478  & 2.285 & 2.285 &
            4.364 & 1.379 & 4.380 & 4.380 &
            1.402 & 0.143  & 1.403 & 1.403 \\
        \cline{4-20} &  & & 20 & 
            0.804 & 0.746 & 0.803 & 0.803 &
            2.285 & 1.810  & 2.285 & 2.285 &
            4.378 & 1.750  & 4.380 & 4.381 &
            1.403 & 0.317  & 1.404 & 1.403 \\
        \cline{4-20} &  \\ [-6pt]
        
        \cline{4-20} \multirow{6}{*}{\textbf{(e)}} & 
        \multirow{6}{*}{\rotatebox[origin=c]{90}{\textbf{Deg Dist Err}}} & 
        \multirow{6}{*}{\rotatebox[origin=c]{90}{Privacy Budget}} & 
        0.5 &
            94.128 & 83.413 & 99.008 & 100.571 &
            128.879 & 43.741 & 139.005 & 151.428 &
            127.674 & 37.192 & 146.154 & 158.475 &
            155.642 & 54.630 & 170.022 & 183.639 \\
        \cline{4-20} &  & & 1 & 
            91.339 & 83.474 & 98.752 & 104.151 &
            144.335 & 49.805 & 150.567 & 143.638 &
            142.426 & 43.964 & 158.496 & 155.661 &
            174.046 & 56.257 & 171.132 & 185.990 \\
        \cline{4-20} &  & & 2 & 
            93.712 & 87.680 & 103.553 & 100.165 &
            139.879 & 46.783 & 141.648 & 157.253 &
            156.606 & 43.625 & 164.088 & 163.292 &
            183.617 & 59.269 & 184.026 & 187.111 \\
        \cline{4-20} &  & & 5 & 
            101.422 & 94.255  & 100.542 & 107.789 &
            150.051 & 62.352  & 161.096 & 161.096 &
            160.821 & 43.890 & 166.100 & 158.331 &
            184.900 & 53.908 & 191.438 & 188.151 \\
        \cline{4-20} &  & & 10 & 
            106.893 & 99.562  & 107.780 & 107.789 &
            154.625 & 81.016  & 161.096 & 161.100 &
            168.306 & 46.534  & 168.201 & 170.428 &
            191.050 & 62.076 & 185.261 & 187.344 \\
        \cline{4-20} &  & & 20 & 
            107.790 & 97.541  & 107.785 & 107.792 &
            161.096 & 111.516  & 161.096 & 161.096 &
            170.425 & 46.896  & 170.429 & 170.431 &
            184.146 & 64.060 & 189.230 & 191.454 \\
        \cline{4-20} &  \\ [-6pt]

        \cline{4-20} \multirow{6}{*}{\textbf{(f)}} & 
        \multirow{6}{*}{\rotatebox[origin=c]{90}{\hspace{10pt}\textbf{Betw Ctr Err}}} & 
        \multirow{6}{*}{\rotatebox[origin=c]{90}{Privacy Budget}} & 
        0.5 & 
            7.565 & 5.345 & 7.858 & 8.076 &
            13.711 & 9.611 & 14.024 & 14.112 &
            11.309 & 8.170 & 11.677 & 11.835 &
            3.718 & 2.655 & 3.863 & 3.902 \\
        \cline{4-20} &  & & 1 &  
            7.848 & 5.773 & 8.116 & 8.172 &
            13.979 & 9.565 & 14.123 & 14.159 &
            11.632 & 8.161 & 11.862 & 11.946 &
            3.841 & 2.649 & 3.901 & 3.925 \\
        \cline{4-20} &  & & 2 & 
            8.084 & 6.480 & 8.176 & 8.183 &
            14.088 & 9.188 & 14.188 & 14.216 &
            11.832 & 8.151 & 11.960 & 12.000 &
            3.906 & 2.656 & 3.933 & 3.940 \\
        \cline{4-20} &  & & 5 & 
            8.158 & 6.918 & 8.152 & 8.198 &
            14.197 & 9.613 & 14.218 & 14.219 &
            11.971 & 8.231 & 12.013 & 12.021 &
            3.931 & 2.650 & 3.942 & 3.948 \\
        \cline{4-20} &  & & 10 & 
            8.181 & 7.455 & 8.175 & 8.191 &
            14.229 & 10.751 & 14.218 & 14.215 &
            12.007 & 8.560 & 12.035 & 12.028 &
            3.943 & 2.654 & 3.946 & 3.946 \\
        \cline{4-20} &  & & 20 &  
            8.193 & 7.754 & 8.200 & 8.202 &
            14.216 & 12.434 & 14.225 & 14.228 &
            12.027 & 8.870 & 12.034 & 12.033 &
            3.945 & 2.617 & 3.948 & 3.947 \\
        \cline{4-20} &  \\ [-6pt]

        \cline{4-20} \multirow{6}{*}{\textbf{(h)}} & 
        \multirow{6}{*}{\rotatebox[origin=c]{90}{\hspace{2pt}\textbf{$\boldsymbol{k}$-core  Err}}} & 
        \multirow{6}{*}{\rotatebox[origin=c]{90}{Privacy Budget}} & 
        0.5 & 
            3.531 & 5.632 & 3.636 & 3.695 &
            10.614 & 20.947 & 10.923 & 11.016 &
            19.155 & 21.631 & 21.734 & 22.536 &
            58.470 & 36.366 & 60.391 & 61.147 \\
        \cline{4-20} &  & & 1 &  
             3.632 & 5.701 & 3.693 & 3.712 &
             10.877 & 17.557 & 11.020 & 11.089 &
             21.503 & 23.456 & 22.680 & 23.082 &
             60.113 & 34.935 & 61.174 & 61.546 \\
        \cline{4-20} &  & & 2 & 
             3.688 & 4.330 & 3.717 & 3.717 &
             11.005 & 15.507 & 11.080 & 11.098 &
             22.557 & 22.318 & 23.133 & 23.314 &
             61.105 & 34.603 & 61.601 & 61.718 \\
        \cline{4-20} &  & & 5 & 
             3.710 & 4.158 & 3.708 & 3.713 &
             11.083 & 11.637 & 11.109 & 11.116 &
             23.158 & 20.309 & 23.325 & 23.356 &
             61.616 & 32.929 & 61.756 & 61.781 \\
        \cline{4-20} &  & & 10 & 
            3.709 & 3.501 & 3.718 & 3.719 &
            11.108 & 10.185 & 11.118 & 11.110 &
            23.320 & 16.266 & 23.351 & 23.361 &
            61.737 & 31.992 & 61.771 & 61.758 \\
        \cline{4-20} &  & & 20 & 
            3.717 & 3.600 & 3.712 & 3.716 &
            11.118 & 10.451 & 11.115 & 11.119 &
            23.377 & 10.551 & 23.366 & 23.372 &
            61.736 & 35.002 & 61.781 & 61.728 \\
        \cline{4-20} &  \\ [-5pt]
    \end{tabular}
    \caption{Comparison across privacy notions: Edge-DP (E-DP), Node-DP (N-DP), Incidence-DP (I-DP), and Vertex Participation Privacy (VPP). All values are reported to three decimal places. Clustering coefficient results (originally row (g)) are omitted as they were nearly identical across all privacy budgets and DP notions, differing only by dataset. Their values, $\boldsymbol{\times 10^{-3}}$ to three decimal places, were 5.184, 5.072, 48.314, and 134.423, for Gnutella25, Digg, Rabobank, and Epinions respectively. Density results are reported at $\boldsymbol{\times 10^{-7}}$, Harmonic Diameter at $\boldsymbol{\times 10^{-1}}$, Degree Distribution at $\boldsymbol{\times 10}$, Betweenness Centrality at $\boldsymbol{\times 10^{-5}}$, and $\boldsymbol{k}$-core at $\boldsymbol{\times 10^{-1}}$. Distributional errors are quantified with Wasserstein distance, Harmonic Diameter with relative error, and the remaining with absolute error.}
    \label{tab:second-results}
    \vspace{-4mm}
\end{table*}

The evaluation draws comparisons across each of the DP notions explored in this work: Edge-DP, Node-DP, Incidence-DP, and VPP. To do so, we instantiate a release mechanism for each DP notion with our Incidence-based DP graph release framework (Alg.~\ref{alg:incidence-dp-graph-release}), using the degree distribution as the utility metric. This evaluation isolates the effect of the neighbouring relation, under the same algorithmic procedure; the only differences across the mechanisms are the noise calibration and cardinality estimation adapted to each neighbouring relation as described in Sec.~\ref{incidence-dp.mechanism-design.release-mechanisms}, to accommodate the various DP notions. The evaluation setup otherwise follows that of Sec.~\ref{applications-and-evaluations.releases}, using the same privacy budgets, datasets, and metrics.

The results are presented in Table~\ref{tab:second-results}. While all four notions are discussed, we place a particular emphasis on comparing VPP with Node-DP, as these align most closely in their privacy target (i.e., they both target vertex-level privacy).

We observe that Edge-DP and Incidence-DP mechanisms achieve no error in the vertex count (Table~\ref{tab:second-results}(a)), since these notions preserve vertex cardinality by design. For the remaining notions, which require noising vertex cardinality, we observe that VPP achieves noticeably lower errors than Node-DP. For edge count error (Table~\ref{tab:second-results}(b)), Edge-DP, Incidence-DP, and VPP all achieve consistently lower errors compared to that of Node-DP. The effect of these results is also observable in the density error results (Table~\ref{tab:second-results}(c)), where VPP is shown to replicate sparsity far more accurately than Node-DP, almost to the level of Edge- and Incidence-DP, despite these being weaker notions of privacy. Overall, the observed errors align with the scale of noise incurred by the notions' respective sensitivities, and the results indicate that VPP replicates the size and density of graphs considerably more accurately than Node-DP.

Node-DP yielded the lowest harmonic diameter error (Table~\ref{tab:second-results}(d)) across all settings despite larger edge count errors than VPP. Because the degree distribution does not determine shortest paths, Node-DP’s perturbations may partly offset changes in path lengths introduced by graph reconstruction.

Importantly, for the remaining distributional-error metrics, a more nuanced interpretation of the results is required beyond observing the raw error values, for similar reasons as discussed in Sec.~\ref{applications-and-evaluations.releases.results-and-discussion}. Specifically, most established distributional distances, including the Wasserstein, do not account for sample size; instead, they interpret distributions in a normalised fashion. Thus, despite being highly inaccurate in some fundamental properties (e.g., Node-DP edge count error), errors may be calculated as lower when coarser data granularity replicates the true distribution well. Thus, when assessing graph similarity, it is important to consider whether basic properties such as size and density are replicated well before interpreting results of higher-order metrics. 

Errors for the degree (Table~\ref{tab:second-results}(e)), betweenness centrality (Table~\ref{tab:second-results}(f)), and $k$-core (Table~\ref{tab:second-results}(h)) distributions appear slightly higher for VPP than Edge- and Incidence-DP. 
Node-DP tends to yield the lowest errors in these metrics, despite having the highest sensitivity and yielding exceedingly large errors in graph size and density. The fact that Node-DP produced more accurate results than both VPP and Edge-DP despite its substantially higher sensitivities suggests that downstream utility is influenced by factors beyond sensitivity alone, including the interaction between the released statistics and the synthesis procedure. This also indicates the same granularity issue mentioned above. Thus, the lower errors shown for Node-DP must be interpreted within the context of the other metrics. Furthermore, these results should not be viewed as evidence of a general advantage for Node-DP, as other studies have also reported limited utility associated with its greater sensitivity compared to Edge-DP~\cite{Kasiviswanathan13a, Yang21, DSilva26}. Across these higher-order metrics, VPP achieves only slightly higher errors than Edge-DP, suggesting an ability to preserve higher-order structure despite providing privacy guarantees over a generally larger structural contribution.

Note, VPP's utility advantages should also be interpreted within the context of its intended threat model. Lower accuracy levels using Node-DP reflect the cost of protecting a larger structural contribution under Node-DP, whereas VPP intentionally adopts a more relaxed privacy target by decoupling vertex privacy from protecting all incident relationships. Thus, our results do not suggest that VPP generally dominates Node-DP, but rather that substantial utility gains are possible when the privacy objective is centred on vertices rather than complete incident neighbourhoods.

Thus, these results support VPP as a favourable option for balancing privacy and utility when such a privacy objective is appropriate. Compared with those of Node-DP, graphs generated with our incidence-based graph release framework under VPP appear to produce a more balanced replication of fundamental and higher-order structural properties. Thus, VPP is a viable alternative to Node-DP in vertex-centric graph privacy. %

\section{Evaluation of a Release Mechanism based on the Joint Degree Distribution}\label{jdd-mechanism}
The release mechanism evaluated in Sec.~\ref{applications-and-evaluations.releases} was based on the degree distribution. Following a similar approach, we use our incidence-based DP graph release framework to design another VPP mechanism based on the joint degree distribution. Due to the computational hardness of this, evaluation was only feasible on small graphs. Accordingly, the results should be viewed as a brief preliminary evaluation rather than as a comprehensive evaluation. The same methodology, metrics, and privacy budgets as the evaluation in Sec.~\ref{applications-and-evaluations.releases} are used for this evaluation.

\vspace{10mm}
\paragraph{Dataset}

\begin{table}[!b]
    \centering \small
    \begin{tabular}{|r|c|c|c|c|}
        \hline & \textbf{Infect Dublin} \\
        \hline $|V|$             & 410 \\
        \hline $|E|$             & 2765 \\
        \hline $\Delta$          & 50 \\
        \hline Density           & 0.033 \\
        \hline Harmonic Diameter & 3.091 \\
        \hline 
    \end{tabular}
    \caption{Dataset properties after preprocessing.}
    \label{tab:jdd-dataset}
    \vspace{-5mm}
\end{table}

Due to the aforementioned computational limitation, evaluation of this mechanism on the datasets used in Sec.~\ref{applications-and-evaluations.releases} was infeasible. Thus, we introduce a smaller dataset, Infect Dublin~\cite{InfectDublin}, representing a human physical proximity (contact) network. The same preprocessing as per Sec.~\ref{applications-and-evaluations.releases} was applied, thus note that the DP guarantees evaluated apply to the preprocessed graphs. Infect Dublin's properties after preprocessing are provided in Table~\ref{tab:jdd-dataset}.

\paragraph{Implementation Details}
In a privatised joint degree matrix $Q$, denote the estimated entry for element $\{i,j\}$ as $q_{i,j}$. Similarly to the degree distribution-based mechanism, to ensure $Q$ is graphic, we run the following mixed integer program (MIP). The constraints ensure that the resultant matrix $\hat{Q}$ is graphic~\cite{Gjoka13, Stanton12}. The graph is then reconstructed by invoking the algorithm from~\cite{Gjoka15}.

{\small
\begin{align*}
\text{minimise} \quad   & \sum d_{ij} \\
\text{subject to} \quad & |g_{ij} - q_{ij}| \le d_{ij}\\
                        & n_k = \frac{2g_{kk} + \sum_{j \neq k} g_{kj}}{k} \quad \forall{k \in \llbracket 1, \Delta \rrbracket } \\
                        & g_{ij} \le n_i n_j \\
                        & g_{ii} \le \binom{n_i}{2} \\
                        & n_k \in \mathbb{N} \\
                        & g_{ij} \in \mathbb{N}  \quad \forall i,j \in \llbracket 1, \Delta \rrbracket , j \ge i \\
                        & d_{ij} \in \mathbb{R}_{\ge 0} \quad \forall i,j \in \llbracket 1, \Delta \rrbracket , j \ge i.
\end{align*}
}

Note that this requires a quadratic number of variables and constraints, thus making the mechanism significantly more computationally intensive than the degree-distribution-based mechanism. Preliminary testing indicated that, given our computational resources, evaluation became infeasible for graphs with more than approximately 500 vertices. Our implementation solves the MIP with a $1\%$ optimality gap and a 1 hour time limit. Successful graph-generation runs completed in $<60$ seconds, excluding failed, timed-out, and restarted attempts.

\paragraph{Results and Discussion}
\begin{table}
    \footnotesize
    \centering
    \setlength{\tabcolsep}{4pt}
    \begin{tabular}{c@{\hspace{3pt}}c@{\hspace{3pt}}c|r||ccccc|}

        \cline{4-9} \multirow{7}{*}{\textbf{(a)}} & 
        \multirow{7}{*}{\rotatebox[origin=c]{90}{\textbf{$\boldsymbol{|V|}$ Err}}} & 
        \multirow{7}{*}{\rotatebox[origin=c]{90}{Privacy Budget}} & $\boldsymbol{\epsilon}$ &
        $\boldsymbol{\pi_v}$ & $\boldsymbol{\pi_e}$ & \scriptsize{{\color{black!90} \textit{PrivDPR*}}} & \textbf{VPP (DD)} & \textbf{VPP (JDD)} \\
        \noalign{\vskip0.25pt}\cline{4-9}\noalign{\vskip-1pt}\cline{4-9}\noalign{\vskip0.75pt}  & & & 0.5 & 
                301.4 & 45.4 & 0.0 & 22.4 & 11.4 \\
        \cline{4-9}  & & & 1 & 
                301.4 & 22.3 & 0.0 & 15.3 & 7.5 \\
        \cline{4-9}  & & & 2 & 
                301.4 & 11.0 & 0.0 & 8.0 & 12.3 \\
        \cline{4-9}  & & & 5 & 
                301.4 & 4.0 & 0.0 & 2.1 & 17.8 \\
        \cline{4-9}  & & & 10 & 
                301.4 & 1.8 & 0.0 & 0.5 & 7.3 \\
        \cline{4-9}  & & & 20 & 
                301.4 & 0.8 & 0.0 & 0.4 & 12.5 \\
        \cline{4-9} \\ [-5pt]
 
        \cline{4-9} 
        \multirow{6}{*}{\textbf{(b)}} & 
        \multirow{6}{*}{\rotatebox[origin=c]{90}{\textbf{$\boldsymbol{|E|}$ Err}}} & 
        \multirow{6}{*}{\rotatebox[origin=c]{90}{Privacy Budget}} & 
         0.5 & 
            4369.7 & 2757.2 & 2356.4 & 136.7 & 102.0 \\
        \cline{4-9} &   & & 1 &  
            4369.7 & 2757.0 & 2355.9 & 125.8 & 75.9 \\
        \cline{4-9} &   & & 2 & 
            4369.7 & 2755.2 & 2356.5 & 120.9 & 84.3 \\
        \cline{4-9} &   & & 5 & 
            4369.7 & 2749.8 & 2356.4 & 131.6 & 71.3 \\
        \cline{4-9} &   & & 10 &  
            4369.7 & 2740.8 & 2356.4 & 123.1 & 83.2 \\
        \cline{4-9} &   & & 20 & 
            4369.7 & 2718.7 & 2356.3 & 132.9 & 120.3 \\
        \cline{4-9} &  \\ [-5pt]

        \cline{4-9} \multirow{6}{*}{\textbf{(c)}} & 
        \multirow{6}{*}{\rotatebox[origin=c]{90}{\textbf{Density Err}}} & 
        \multirow{6}{*}{\rotatebox[origin=c]{90}{Privacy Budget}} & 
        0.5 &
            0.53490 & 0.03290 & 0.02810 & 0.00318 & 0.00214 \\
        \cline{4-9} &  & & 1 & 
            0.53490 & 0.03290 & 0.02810 & 0.00310 & 0.00194 \\
        \cline{4-9} &  & & 2 & 
            0.53490 & 0.03287  & 0.02811 & 0.00170 & 0.00158 \\
        \cline{4-9} &  & & 5 & 
            0.53490 & 0.03280 & 0.02810 & 0.00158 & 0.00251 \\
        \cline{4-9} &  & & 10 & 
            0.53490 & 0.03269 & 0.02810 & 0.00151 & 0.00160 \\
        \cline{4-9} &  & & 20 & 
            0.53490 & 0.03243 & 0.02810 & 0.00158 & 0.00190 \\
        \cline{4-9} &  \\ [-5pt]

        \cline{4-9} \multirow{6}{*}{\textbf{(d)}} & 
        \multirow{6}{*}{\rotatebox[origin=c]{90}{\textbf{Harm Diam Err}}} & 
        \multirow{6}{*}{\rotatebox[origin=c]{90}{Privacy Budget}} & %
        0.5 &
            0.584 & 4992 & 4.352 & 0.157 & 0.174 \\
        \cline{4-9} &  & & 1 & 
            0.584 & 3918 & 5.810 & 0.148 & 0.179 \\
        \cline{4-9} &  & & 2 & 
            0.584 & 3408 & 5.061 & 0.156 & 0.178 \\
        \cline{4-9} &  & & 5 & 
            0.584 & 1778 & 5.038 & 0.155 & 0.172 \\
        \cline{4-9} &  & & 10 & 
            0.584 & 888 & 5.538 & 0.154 & 0.178 \\
        \cline{4-9} &  & & 20 & 
            0.584 & 437 & 5.498 & 0.154 & 0.177 \\
        \cline{4-9} &  \\ [-5pt]
        
        \cline{4-9} \multirow{6}{*}{\textbf{(e)}} & 
        \multirow{6}{*}{\rotatebox[origin=c]{90}{\textbf{Deg Dist Err}}} & 
        \multirow{6}{*}{\rotatebox[origin=c]{90}{Privacy Budget}} & 
        0.5 &
            6.539 & 188.995 & 50.319 & 2.837 & 0.561 \\
        \cline{4-9} &  & & 1 & 
            6.539 & 161.255 & 53.461 & 2.517 & 0.547 \\
        \cline{4-9} &  & & 2 & 
            6.539 & 142.877 & 48.617 & 1.393 & 0.575 \\
        \cline{4-9} &  & & 5 & 
            6.539 & 103.118 & 50.307 & 1.022 & 0.671 \\
        \cline{4-9} &  & & 10 & 
            6.539 & 74.250 & 52.492 & 0.939 & 0.512 \\
        \cline{4-9} &  & & 20 & 
            6.539 & 70.627 & 50.057 & 0.884 & 0.618 \\
        \cline{4-9} &  \\ [-5pt]

        \cline{4-9} \multirow{6}{*}{\textbf{(f)}} & 
        \multirow{6}{*}{\rotatebox[origin=c]{90}{\hspace{10pt}\textbf{Betw Ctr  Err}}} & 
        \multirow{6}{*}{\rotatebox[origin=c]{90}{Privacy Budget}} & 
        0.5 & 
            2.572 & 0.645 & 3.057 & 0.332 & 0.298 \\
        \cline{4-9} &  & & 1 &  
            2.572 & 0.645 & 1.955 & 0.332 & 0.299 \\
        \cline{4-9} &  & & 2 & 
            2.572 & 0.645 & 3.075 & 0.338 & 0.296 \\
        \cline{4-9} &  & & 5 & 
            2.572 & 0.645 & 2.904 & 0.339 & 0.294 \\
        \cline{4-9} &  & & 10 & 
            2.572 & 0.645 & 2.049 & 0.340 & 0.303 \\
        \cline{4-9} &  & & 20 &  
            2.572 & 0.645 & 2.161 & 0.341 & 0.301 \\
        \cline{4-9} &  \\ [-5pt]

        \cline{4-9} \multirow{6}{*}{\textbf{(g)}} & 
        \multirow{6}{*}{\rotatebox[origin=c]{90}{\hspace{2pt}\textbf{Clust Coef  Err}}} & 
        \multirow{6}{*}{\rotatebox[origin=c]{90}{Privacy Budget}} & 
        0.5 &
            2.418 & 4.558 & 4.545 & 4.556 & 3.962 \\
        \cline{4-9} &  & & 1 & 
            2.418 & 4.558 & 4.546 & 4.554 & 3.979 \\
        \cline{4-9} &  & & 2 & 
            2.418 & 4.558 & 4.552 & 4.556 & 3.961 \\
        \cline{4-9} &  & & 5 & 
            2.418 & 4.558 & 4.554 & 4.555 & 3.987 \\
        \cline{4-9} &  & & 10 &  
            2.418 & 4.558 & 4.554 & 4.552 & 3.974 \\
        \cline{4-9} &  & & 20 & 
            2.418 & 4.558 & 4.547 & 4.554 & 3.960 \\
        \cline{4-9} &  \\ [-5pt]

        \cline{4-9} \multirow{6}{*}{\textbf{(h)}} & 
        \multirow{6}{*}{\rotatebox[origin=c]{90}{\hspace{2pt}\textbf{$\boldsymbol{k}$-core  Err}}} & 
        \multirow{6}{*}{\rotatebox[origin=c]{90}{Privacy Budget}} & 
        0.5 & 
            40.326 & 8.525 & 7.498 & 1.762 & 1.368 \\
        \cline{4-9} &  & & 1 &  
            40.326 & 8.524 & 7.504 & 1.736 & 1.354 \\
        \cline{4-9} &  & & 2 & 
            40.326 & 8.517 & 7.510 & 1.737 & 1.290 \\
        \cline{4-9} &  & & 5 & 
            40.326 & 8.495 & 7.514 & 1.746 & 1.436 \\
        \cline{4-9} &  & & 10 & 
            40.326 & 8.458 & 7.480 & 1.746 & 1.387 \\
        \cline{4-9} &  & & 20 & 
            40.326 & 8.370 & 7.489 & 1.740 & 1.358 \\
        \cline{4-9} &  \\ [-5pt]
    \end{tabular}
    \caption{Comparison of the joint degree distribution VPP mechanism on the Infect Dublin~\cite{InfectDublin} dataset. The VPP mechanism from Sec.~\ref{applications-and-evaluations.releases} is appended with ``(DD)'', while the VPP mechanism introduced in this section is appended with ``(JDD)''. Betweenness Centrality results are reported at $\boldsymbol{\times 10^{-2}}$, Clustering Coefficient at $\boldsymbol{\times 10^{-1}}$, and Harmonic Diameter for $\boldsymbol{\pi_e}$ at the nearest integer. Distributional errors are quantified with Wasserstein distance, Harmonic Diameter with relative error, and the remaining with absolute error.}
    \label{tab:jdd-results}
\end{table}

The results are shown in Table~\ref{tab:jdd-results}. We refer to the VPP mechanism from Sec.~\ref{applications-and-evaluations.releases} as VPP (DD), and the current mechanism introduced in this section as VPP (JDD). Across most evaluation metrics, VPP (JDD) improves upon VPP (DD). This improvement is expected, as the joint degree distribution preserves more structural information than the degree distribution alone, enabling the synthetic graph generation process to more faithfully capture properties of the original graph. However, VPP (JDD) also exhibits higher variance, reflecting the increased sensitivity of the joint degree distribution and the correspondingly larger amount of noise required for satisfying DP. Consequently, the utility benefits of the richer statistic must be balanced against its higher sensitivity. In some cases, the increased noise required to privatise the joint degree distribution outweighs the advantages obtained from its higher structural fidelity.

This effect is most apparent in the vertex count, edge count, and density errors. The utility gains provided by the richer joint degree distribution are not uniform across privacy regimes. In low-privacy settings, VPP (JDD) can exhibit higher vertex count errors than VPP (DD), indicating that the increased noise required by the higher-sensitivity statistic may offset the benefits of the additional structural information it captures. Nevertheless, VPP (JDD) yields consistently lower edge count errors than VPP (DD). The trade-off is also reflected in the density results, where VPP (JDD) does not consistently outperform VPP (DD).

VPP (JDD) performs marginally worse than VPP (DD) for harmonic diameter. Since harmonic diameter reflects global path structure rather than local degree correlations, the additional information captured by the joint degree distribution may provide little benefit for this metric. In contrast, the higher sensitivity of the joint degree distribution necessitates more noise, which may account for the observed degradation in accuracy.

As in Sec.~\ref{applications-and-evaluations.releases}, distributional results require a careful interpretation due to the effects of data granularity on distributional distance measures. Expectedly, VPP (JDD) preserves the degree distribution more accurately than VPP (DD), and all baseline mechanisms. The richer structural information captured by the joint degree distribution appears to propagate to several higher-order properties, yielding improved preservation of the betweenness centrality, clustering coefficient, and $k$-core distributions relative to VPP (DD).

Inevitably, these utility improvements come at the cost of increased computational overhead, as the instantiated VPP (JDD) mechanism uses global optimisation procedures analogous to those used by the degree distribution-based VPP mechanism, but over a substantially richer statistic. As with VPP (DD), this cost could potentially be reduced through approximate optimisation methods, albeit at the expense of utility due to reduced optimisation accuracy. The implications of this utility-efficiency trade-off are not quantified in the present evaluation and represent an interesting direction for future work. While the results for VPP (JDD) appear promising, they should be viewed as preliminary, as the evaluation is limited to a single dataset and a single instantiation of a JDD-based VPP mechanism. A broader evaluation across additional datasets and implementation choices would help better characterise the benefits and limitations of adopting the joint degree distribution as the utility metric within our incidence-based graph release framework.

\end{document}